\PassOptionsToPackage{hyphens}{url}
\documentclass[11pt, a4paper]{article}

\usepackage[top=22mm, bottom=22mm, left=30mm, right=30mm]{geometry}
\usepackage{amsmath, amssymb, amsthm}
\usepackage{bm}
\usepackage{booktabs}
\usepackage{graphicx}
\usepackage{xcolor}
\usepackage{cite}
\usepackage[width=0.92\textwidth]{caption}
\usepackage[colorlinks=true]{hyperref}

\definecolor{linknavy}{HTML}{002B5C}
\hypersetup{
    linkcolor=linknavy,
    citecolor=linknavy,
    urlcolor=linknavy,
    pdftitle={Geometry-Weighted Cut Entropies of Finite Ising Tensor Networks},
    pdfauthor={Jiang Zhang}
}

\newcommand{\doi}[1]{\href{https://doi.org/#1}{doi:\nolinkurl{#1}}}

\newtheorem{theorem}{Theorem}[section]
\newtheorem{proposition}[theorem]{Proposition}
\newtheorem{corollary}[theorem]{Corollary}
\theoremstyle{definition}
\newtheorem{definition}[theorem]{Definition}
\theoremstyle{remark}
\newtheorem{remark}[theorem]{Remark}

\newcommand{\Cent}{\mathcal{C}_{\mathrm{ent}}}
\newcommand{\Calg}{\mathcal{C}_{\mathrm{alg}}}
\newcommand{\Cmode}{\mathcal{C}_{\mathrm{mode}}}
\newcommand{\conv}{\operatorname{conv}}
\newcommand{\Perim}{\operatorname{Perim}}
\newcommand{\Area}{\operatorname{Area}}
\newcommand{\rank}{\operatorname{rank}}

\title{\Large\textbf{Geometry-Weighted Cut Entropies of Finite Ising Tensor Networks}}
\author{Jiang Zhang\\[4pt]
{\small\itshape Department of Physics, South China University of Technology, Guangzhou, China}\\
{\small\texttt{jonney@scut.edu.cn}}}
\date{\today}

\begin{document}

\maketitle

\begin{abstract}
\noindent Passing from two to three dimensions (2D to 3D) in Ising tensor networks replaces line cuts by fluctuating membranes, sharply raising contraction cost and altering loop redundancies. Meanwhile, Euclidean geometry in Strassen's tensor spectrum prices sharing one coherent bit across spatial sites by the first intrinsic volume of their convex hull---half the perimeter in 2D, yet still linear in system size in 3D. Here we study what physical and computational structure is captured by averaging bipartite entanglement entropy across isotropic hyperplane cuts of finite 2D and 3D Ising networks. Although not an additive spectral invariant, this directional average equals half the first intrinsic volume of a spatially projected entanglement polytope, coupling multipartite correlations directly to open-leg geometry. Stretching a probe cuboid at a fixed 3D state drives the normalized cost across the single-bit benchmark, revealing a joint response of state and geometry rather than a standalone phase indicator. Across frustrated spin-glass slabs with matched mid-cut dimensions, 3D membranes suffer far larger truncation errors than 2D cuts, showing positive within-group correlation (comparable to uniform cut averages) versus negative correlation in 2D. Exact directional weights further calibrate tensor renormalization and loop filtering, finite-ring central-charge extraction, and spin-glass crossovers.
\end{abstract}

\section{Introduction}
\label{sec:intro}

The transition from two to three spatial dimensions in the classical Ising model marks a classic divide in statistical mechanics and computational complexity. In two dimensions ($d = 2$), Onsager's transfer-matrix solution~\cite{Onsager1944}, Kaufman's finite-torus spinor analysis~\cite{Kaufman1949}, and Kasteleyn's planar Pfaffian dimer mapping~\cite{Kasteleyn1963} yield exact zero-field partition functions. With quenched bond disorder ($J_{ij} \in \{\pm J\}$), ground states on planar 2D graphs remain computable in polynomial time via minimum-weight perfect matching~\cite{Bieche1980}, and finite-temperature spin-glass order is absent ($T_c^{\mathrm{SG,2D}} = 0$)~\cite{MorgensternBinder1980, HartmannYoung2001, ParisenToldin2010}. In three dimensions ($d = 3$), non-planar crossings obstruct free-fermion factorizations: Monte Carlo simulations determine the simple-cubic ferromagnetic critical coupling $\beta_c^{\mathrm{3D}} = 0.221654626(5)$ to high precision~\cite{Ferrenberg2018}, while the conformal bootstrap determines the universal scaling dimensions and operator-product-expansion coefficients of the 3D Ising conformal field theory (CFT)~\cite{ElShowk2012}. With frustrated 3D $\pm J$ disorder, computing ground states or exact partition functions becomes $\mathrm{NP}$-hard~\cite{Barahona1982, Istrail2000}.

In tensor-network representations of classical spin partition functions~\cite{LevinNave2007, GuWen2009, Xie2012HOTRG, Vanhecke2023}, exact contraction cost scales exponentially with interaction-graph treewidth~\cite{MarkovShi2008}, growing as $\mathcal{O}(\exp(L))$ in 2D versus $\mathcal{O}(\exp(L^2))$ in 3D for linear size $L$. Approximate coarse-graining schemes---including the Tensor Renormalization Group (TRG)~\cite{LevinNave2007}, Higher-Order TRG (HOTRG)~\cite{Xie2012HOTRG}, and Anisotropic TRG (ATRG)~\cite{Adachi2020ATRG}---cap bond dimensions at $\chi$, yet encounter different ultraviolet (UV) redundancy topologies. In 2D, short-range plaquette loops form Corner Double-Line (CDL) fixed points~\cite{GuWen2009} that are removed by entanglement-filtering methods such as Tensor Network Renormalization (TNR)~\cite{EvenblyVidal2015TNR}, Loop-TNR~\cite{YangGuWen2017LoopTNR}, and Graph-Independent Local Truncations (Gilt-TNR)~\cite{Hauru2018Gilt}. In 3D, block-face entanglement obeys a two-dimensional area law~\cite{Eisert2010AreaLaw} and unfiltered higher-order SVD (HOSVD) traps extended loop and cage redundancies~\cite{Adachi2020ATRG, Lyu2021PRR}, motivating recent controlled and reflection-symmetric 3D entanglement-filtering RG algorithms~\cite{Lyu2025PRE, Lyu2026PRB}.

Recently, OpenAI's preprints on \emph{Euclidean geometry in the asymptotic spectrum of tensors}~\cite{OpenAI2026Euclidean} and \emph{Arithmetic tensor geometry}~\cite{OpenAI2026ATG} linked Strassen's asymptotic spectrum of tensors~\cite{Strassen1987, Strassen1988, VranaChristandl2015, Christandl2023Universal} to convex geometry. Theorem~1.1 of Ref.~\cite{OpenAI2026Euclidean} constructs logarithmic asymptotic-spectrum prices over any base field for tensors with leg positions in a real Hilbert space $\mathcal{H}$, showing that a 1-bit wire between $x$ and $y$ costs $\|x - y\|_2$, while sharing one coherent bit across a finite set $S \subset \mathcal{H}$ (the diagonal unit tensor $\langle 2 \rangle_S$) costs the segment-normalized mean width $W(S)$ of $\conv(S)$. By Sudakov's Gaussian-width formula and Hadwiger's characterization~\cite{Schneider2014, Kabluchko2016Sudakov}, $W(S)$ coincides with the first intrinsic volume $V_1(\conv(S))$, reducing in $\mathbb{R}^2$ via Cauchy's theorem to half the convex-hull perimeter, $\frac{1}{2}\Perim(\conv(S))$.

We delineate our scope and relation to prior work carefully at the outset. First, Section~1.1 (pp.~2--3) of Ref.~\cite{OpenAI2026Euclidean} already proved via an equilateral-triangle counterexample that averaging flattened matrix log-ranks across hyperplane cuts fails direct-sum additivity and is \emph{not} a Strassen spectral point (nor do we invoke the field-extension stability theorem of Ref.~\cite{OpenAI2026ATG}). Second, the entropy base polytope $B(f_T)$ on the zero-sum hyperplane also appears in Gharahi's construction of a genuine multipartite entanglement measure from its unprojected $(k - 1)$-dimensional volume~\cite{Gharahi2026Polytope}; here we study instead how a prescribed spatial map $X: \mathbb{R}^k \to \mathbb{R}^d$ of the open legs changes the first intrinsic volume $V_1(X B(f_T))$ of this polytope, relating the isotropic hyperplane cut average to a geometric response that can be varied at fixed tensor state. Third, this work does not address analytical solvability or existence of exact critical exponents of the 3D Ising model. Instead, we center the paper on a concrete methodological question: \emph{For a specified Euclidean metric and open-leg geometry $X$, what structural and compressibility information does directionally integrated cut entropy $\Cent(T, X)$ provide beyond a single bipartition, and how does it behave as an a posteriori diagnostic across finite 2D and 3D Ising tensor networks?}

Our main contributions are as follows:
\begin{enumerate}
    \item \textbf{Projected base-polytope identity, cuboid height-crossing bound, and conditional coarea scaling (Section~\ref{sec:theory}):} Contrasting $W(S) = V_1(\conv(S)) = \Theta(L)$~\cite{Schneider2014, Kabluchko2016Sudakov} against $\Theta(L^{d-1})$ contraction cuts, we prove via Strong Subadditivity and Lov\'asz-extension duality~\cite{Bach2013Submodular} that $\Cent(T, X) = \frac{1}{2}V_1(X B(f_T))$ (Proposition~\ref{prop:base_polytope}), deduce a seminorm Lipschitz bound guaranteeing at most one unit crossing as an eight-leg rectangular cuboid $X(h)$ is stretched whenever transverse layer entropy satisfies $S_z < 1$ (Corollary~\ref{cor:cuboid_crossing}), and state a conditional Federer coarea theorem~\cite{Federer1959} on closed 3D block surfaces (Theorem~\ref{thm:coarea_crossover}) together with a unit-chord Clifford torus embedding $\mathbb{T}^d \hookrightarrow \mathbb{R}^{2d}$ (Theorem~\ref{thm:clifford_torus}).
    \item \textbf{Deterministic base-polytope counterfactuals and stratified multi-cut compressibility benchmarks (Section~\ref{sec:exact_benchmarks}):} Evaluating $V_1(X(h) B(f_T))$ deterministically from all $8! = 40{,}320$ greedy permutations on $N = 16$ 3D probe tensors separates state entanglement from coordinate projection $X(h)$ and verifies the unique height crossing $h_* \approx 2.1192$. Across quenched $\pm J$ half-slabs with matched $16$-leg, $256 \times 256$ mid-cut matrices ($2\mathrm{D}\;16^2$ vs.\ $3\mathrm{D}\;4^3$), we establish an $\approx 1{,}770$-fold median rank-$8$ error gap, confirm opposite-sign correlations at the matched depths with nonzero rank-$8$ residual ($h = 4$ and $8$: $\rho_S = +0.74, +0.73$ in 3D versus $-0.22, -0.31$ in 2D, whereas 2D $h \le 3$ has exact rank $\le 2^h \le 8$ and identically zero rank-$8$ error), and benchmark $\Cent/W_{\mathrm{cut}}$ (with and without the target $8\mid 8$ cut) alongside unweighted $86$-cut and $6$-cut axis-aligned averages across three exploratory batches held out from regression fitting (Table~\ref{tab:holdout_baselines}).
    \item \textbf{HOTRG/Gilt calibration, refined 3D multi-$\chi$ peaks, 2D ring CFT, and $\pm J$ slabs (Sections~\ref{sec:rg_flow}--\ref{sec:conclusion}):} Tracking $\tilde{c}_n = \Cent(T^{(n)}, X^{(n)}) / W(X^{(n)})$ up to $L = 64$, we audit CDL Schmidt multiplets, map 2D Gilt sensitivity across $\epsilon_{\mathrm{gilt}}$ against Kaufman's exact $64^2$ torus, and locally refine 3D HOTRG peaks ($\chi = 3$--$6$) down to $\Delta\beta = 2 \times 10^{-5}$. Finally, we prove exact polygon weights and endpoint asymptotics on critical 2D rings to recover the Ising central charge ($c_{\mathrm{fit}} \in [0.4960, 0.4985]$ from two-parameter exact-chord fits) and calibrate finite-slab $\pm J$ exceedance against 3D Nishimori~\cite{Nishimori1981, Hasenbusch2007Nishimori} and spin-glass~\cite{BaityJesi2013Janus} benchmarks.
\end{enumerate}

\section{Intrinsic Volume and Entanglement Base Polytope}
\label{sec:theory}

\subsection{Single-Bit Convex-Hull Cost as First Intrinsic Volume \texorpdfstring{$V_1$}{V1}}
\label{subsec:theorem1_v1}

Let $J = \{1, \dots, k\}$ label open tensor legs at spatial positions $X = (x_1, \dots, x_k)$ in $\mathbb{R}^d$, with point set $S = \{x_1, \dots, x_k\}$. In Strassen's asymptotic spectrum~\cite{Strassen1987, Strassen1988, Christandl2023Universal}, spectral points map tensor semirings to $\mathbb{R}_{\ge 0}$ monotonically under local linear restrictions, multiplicatively under tensor products, and additively under direct sums. Theorem~1.1 of Ref.~\cite{OpenAI2026Euclidean} assigns logarithmic spatial prices over any field such that the $r$-level diagonal unit tensor $\langle r \rangle_S = \sum_{a=1}^r \bigotimes_{j=1}^k e_a^{(j)}$ costs $W(S)\log_2 r$, where
\begin{align}
    W(S) &\;=\; \sqrt{2\pi}\;\mathbb{E}_{g \sim \mathcal{N}(0, I_d)}\!\left[\max_{x \in S}\langle g, x\rangle\right] \nonumber\\
         &\;=\; \sqrt{\frac{\pi}{2}}\;\mathbb{E}_{g \sim \mathcal{N}(0, I_d)}\!\left[\max_{x \in S}\langle g, x\rangle - \min_{x \in S}\langle g, x\rangle\right].
    \label{eq:W_gaussian}
\end{align}
By Sudakov's theorem~\cite{Schneider2014, Kabluchko2016Sudakov}, factoring $g = \|g\|_2\,\hat{u}$ ($\hat{u} \sim \mathrm{Unif}(\mathbb{S}^{d-1})$) relates $W(S)$ to the spherical mean width $\overline{w}_d(K) = \mathbb{E}_{\hat{u}}[h_K(\hat{u}) + h_K(-\hat{u})]$ and support function $h_K(\hat{u}) = \max_{x \in K}\langle \hat{u}, x\rangle$ of $K = \conv(S)$:
\begin{equation}
    W(S) \;=\; \kappa_d\,\overline{w}_d(\conv(S)) \;=\; V_1(\conv(S)),
    \qquad
    \kappa_d \;\equiv\; \sqrt{\frac{\pi}{2}}\,\mathbb{E}[\|g\|_2] \;=\; \frac{\sqrt{\pi}\,\Gamma\!\left(\frac{d+1}{2}\right)}{\Gamma\!\left(\frac{d}{2}\right)}.
    \label{eq:W_intrinsic_v1}
\end{equation}
Integrating $\|g\|_2$ analytically via $\kappa_d$ ($\kappa_1 = 1$, $\kappa_2 = \pi/2$, $\kappa_3 = 2$, $\kappa_4 = 3\pi/4$, $\kappa_6 = 15\pi/16$) removes radial Monte Carlo variance. For $d \in \{1, 2, 3\}$, Eq.~\eqref{eq:W_intrinsic_v1} yields~\cite{Schneider2014}:
\begin{enumerate}
    \item \textbf{Two-site wire ($S = \{x_1, x_2\}$ in $\mathbb{R}^d$):} $W(\{x_1, x_2\}) = \|x_1 - x_2\|_2$.
    \item \textbf{Planar sets ($d = 2$):} By Cauchy's formula,
    \begin{equation}
        W_{\mathrm{2D}}(S) \;=\; \frac{1}{2}\Perim(\conv(S)),
        \label{eq:W_2d_perim}
    \end{equation}
    giving $W_{\mathrm{2D}}(\{0, \dots, L-1\}^2) = 2(L - 1)$ on an $L \times L$ grid.
    \item \textbf{Three-dimensional sets ($d = 3$):} For a convex polyhedron $K = \conv(S)$ with edges $e \in \mathcal{E}(K)$ of length $\ell_e$ and adjacent outward facet unit normals $n_{f_1(e)}, n_{f_2(e)}$ (dihedral angle $\theta_e = \pi - \arccos(n_{f_1(e)}\cdot n_{f_2(e)})$), the Steiner--Minkowski formula gives
    \begin{equation}
        W_{\mathrm{3D}}(S) \;=\; \frac{1}{2\pi}\sum_{e \in \mathcal{E}(\conv(S))} \ell_e\,(\pi - \theta_e)
        \;=\; \frac{1}{2\pi}\sum_{e \in \mathcal{E}(\conv(S))} \ell_e\,\arccos\!\left(n_{f_1(e)} \cdot n_{f_2(e)}\right),
        \label{eq:W_3d_steiner}
    \end{equation}
    giving $W_{\mathrm{3D}}(\{0, \dots, L-1\}^3) = 3(L - 1) \propto L^1$ on an $L^3$ cubic grid.
\end{enumerate}

\begin{figure}[t!]
    \centering
    \includegraphics[width=\textwidth]{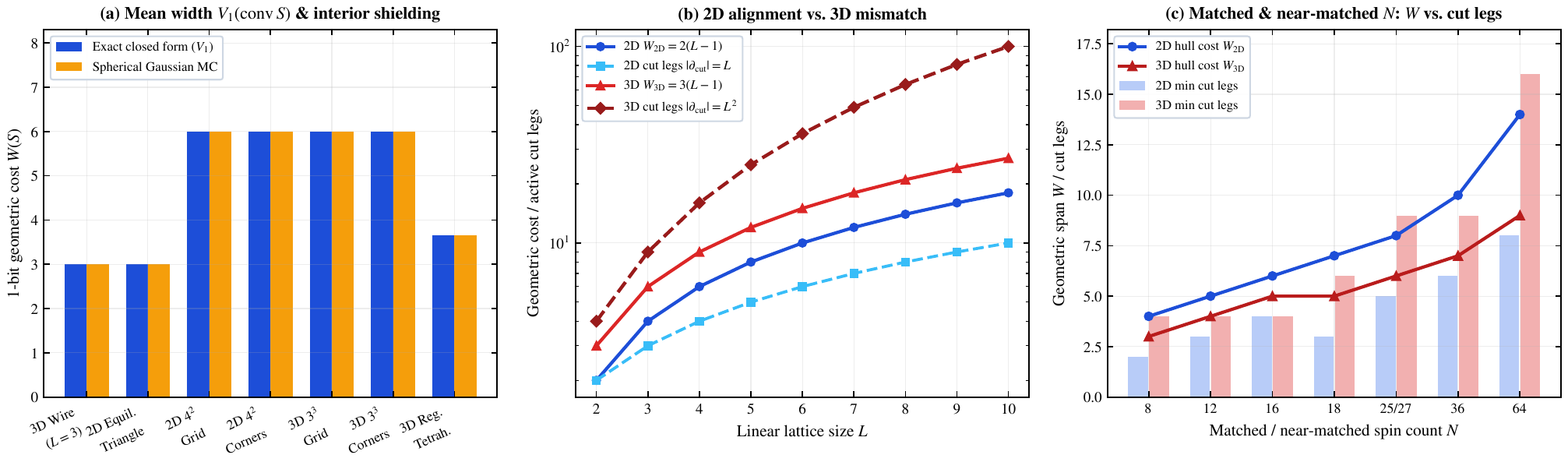}
    \caption{Verification of single-bit convex-hull pricing $W(S) = V_1(\conv(S))$ and its scaling comparison against 2D and 3D contraction cut widths. \textbf{(a)}~Exact closed-form $V_1(\conv(S))$ (blue) versus $10^5$-direction radial-integrated spherical Monte Carlo estimates (orange), illustrating interior-site shielding ($W = 6$ on $4^2$ full grid vs.\ $4$ corners, and on $3^3$ full grid vs.\ $8$ corners). \textbf{(b)}~Linear lattice scaling $L \in [2, 10]$: $W_{\mathrm{2D}} = 2(L-1)$ matches the $\Theta(L)$ scaling of 2D cut width $|\partial_{\mathrm{cut}}| = L$, whereas $W_{\mathrm{3D}} = 3(L-1) = \Theta(L)$ diverges from the $\Theta(L^2)$ 3D membrane cut width. \textbf{(c)}~Matched and near-matched spin-count ($N \in [8, 64]$, including $25$ vs.\ $27$) comparison showing $W_{\mathrm{3D}} < W_{\mathrm{2D}}$ alongside larger minimum cross-section leg counts in 3D for $N \ge 18$.}
    \label{fig:fig1}
\end{figure}

Figure~\ref{fig:fig1} verifies Eqs.~\eqref{eq:W_gaussian}--\eqref{eq:W_3d_steiner} and contrasts $W(\Lambda)$ with plane-sweep frontier leg counts $|\partial_{\mathrm{cut}}| = L^{d-1}$: in 2D both scale as $\Theta(L)$, whereas in 3D $W_{\mathrm{3D}} = 3(L-1)$ remains linear while $|\partial_{\mathrm{cut}}| = L^2$ grows quadratically [Fig.~\ref{fig:fig1}(b)]. At $N = 64$ [$4^3$ vs.\ $8^2$, Fig.~\ref{fig:fig1}(c)], 3D folding lowers the 1-bit span ($W_{\mathrm{3D}} = 9 < W_{\mathrm{2D}} = 14$) while doubling minimum cut legs ($16$ vs.\ $8$).

\subsection{Cut-Entropy Functional and Entanglement Base Polytope}
\label{subsec:radon_choquet}

Let $\mathcal{H}_1, \dots, \mathcal{H}_k$ be finite-dimensional real or complex inner-product spaces ($\mathbb{K} \in \{\mathbb{R}, \mathbb{C}\}$), and let $T \in \bigotimes_{j=1}^k \mathcal{H}_j$ be a nonzero tensor ($T \neq 0$) with leg coordinates $X = (x_1, \dots, x_k) \in \mathbb{R}^{d \times k}$.

\begin{definition}[Geometry-Weighted Cut Functionals]
\label{def:radon_choquet}
For any subset $A \subseteq J = \{1, \dots, k\}$, let $M_A(T)$ denote the matricization of $T$ across $A \mid A^c$ with singular values $\sigma_1 \ge \sigma_2 \ge \cdots \ge 0$ (via the Hermitian Gram matrix $M_A(T) M_A(T)^\dagger$). Setting $\mathcal{I}(T; \emptyset) = \mathcal{I}(T; J) = 0$, define exact algebraic cut log-rank ($\varepsilon = 0$), thresholded log-rank for $0 \le \varepsilon < 1$, and von Neumann cut entropy (in bits):
\begin{align}
    \mathcal{I}_{\mathrm{alg}}(T; A) &\;=\; \log_2 \rank\!\bigl(M_A(T)\bigr), \qquad
    \mathcal{I}_{\mathrm{alg},\varepsilon}(T; A) \;=\; \log_2 \bigl|\{i : \sigma_i > \varepsilon\,\sigma_1\}\bigr|,
    \label{eq:I_alg}\\
    \mathcal{I}_{\mathrm{ent}}(T; A) &\;=\; S_{\mathrm{vN}}(T; A) \;=\; -\sum_{i:\,p_i > 0} p_i \log_2 p_i,
    \qquad p_i \;=\; \frac{\sigma_i^2}{\sum_m \sigma_m^2}.
    \label{eq:I_ent}
\end{align}
(Restricting $0 \le \varepsilon < 1$ ensures $\sigma_1 > 0$ is always retained for $T \neq 0$; numerically we set $\varepsilon = 10^{-9}$ in $\mathcal{I}_{\mathrm{alg},\varepsilon}$ and clip noise probabilities $p_i \le 10^{-15}$ in $\mathcal{I}_{\mathrm{ent}}$.) For $\mathrm{mode} \in \{\mathrm{ent}, \mathrm{alg}\}$, define
\begin{align}
    \Cmode(T, X)
    &\;=\; \sqrt{\frac{\pi}{2}}\;\mathbb{E}_{g \sim \mathcal{N}(0, I_d)}\!\left[
        \int_{-\infty}^{+\infty} \mathcal{I}_{\mathrm{mode}}\!\bigl(T;\; \{j \in J : \langle g, x_j\rangle \le \tau\}\bigr)\,d\tau
    \right]
    \nonumber\\
    &\;=\; \sqrt{\frac{\pi}{2}}\;\mathbb{E}_{g \sim \mathcal{N}(0, I_d)}\!\left[
        \sum_{m=1}^{k-1} \bigl(\langle g, x_{\pi_g(m+1)}\rangle - \langle g, x_{\pi_g(m)}\rangle\bigr)\,
        \mathcal{I}_{\mathrm{mode}}\!\bigl(T;\; A_g(m)\bigr)
    \right],
    \label{eq:C_ATG_def}
\end{align}
where $\pi_g$ sorts $\langle g, x_{\pi_g(1)}\rangle \le \cdots \le \langle g, x_{\pi_g(k)}\rangle$ and $A_g(m) = \{\pi_g(1), \dots, \pi_g(m)\}$.
\end{definition}

\begin{remark}[Direct-sum non-additivity and local unitary gauge]
\label{rem:precedent_and_gauge}
(i)~\emph{Direct-sum counterexample~\cite{OpenAI2026Euclidean}:} As shown in Section~1.1 of Ref.~\cite{OpenAI2026Euclidean}, hyperplane-averaged cut functionals are not Strassen spectral points. On a unit equilateral triangle $ABC \subset \mathbb{R}^2$ ($W = 3/2$, single-vertex cut weights $1/2$), $U = \mathrm{wire}_{AB} \otimes |0\rangle_C$ and $V = |0\rangle_A \otimes \mathrm{wire}_{BC}$ satisfy $2^{\Calg(U)} = 2^{\Calg(V)} = 2$, whereas $U \oplus V$ has vertex-cut ranks $(3, 4, 3)$, giving $2^{\Calg(U \oplus V)} = \sqrt{3\cdot 4\cdot 3} = 6 \neq 4$ (equivalent under $1/3$-averaging to OpenAI's $36^{1/3} \neq 2\cdot 4^{1/3}$; similarly $\Cent(U \oplus V) = 2.5 \neq 2$).
(ii)~\emph{Local gauge group:} Exact $\Calg$ ($\varepsilon = 0$) is $\prod_j \mathrm{GL}(\mathcal{H}_j)$-invariant, whereas $\Cent$ is invariant under nonzero scalar rescaling and \emph{local orthogonal/unitary} maps $\bigotimes_{j=1}^k U_j \in \prod_j \mathrm{U}(\mathcal{H}_j)$, not general $\mathrm{GL}$ maps: applying $\mathrm{diag}(1, t) \otimes I_2$ ($t > 0$) to a unit-length Bell pair keeps $\Calg = 1$ but varies $\Cent(t) = H_2(1/(1+t^2))$ from $1$ ($t = 1$) to $0.7219$ ($t = 2$) and $0.3228$ ($t = 4$). Evaluating $\Cent$ thus requires a fixed orthonormal leg basis.
\end{remark}

Despite failing direct-sum additivity, $\Cent(T, X)$ admits an exact convex-geometric representation via submodular duality~\cite{Bach2013Submodular} and spatial projection of the entropy base polytope~\cite{Gharahi2026Polytope} (proved in Appendix~\ref{app:proof_prop1}):

\begin{proposition}[Entanglement Base Polytope, Additivity, and Wire Capacity Bound]
\label{prop:base_polytope}
Let $T \in \bigotimes_{j=1}^k \mathcal{H}_j$ be nonzero with leg coordinates $X = (x_1, \dots, x_k) \in \mathbb{R}^{d \times k}$.
\begin{enumerate}
    \item \emph{(Base-polytope intrinsic-volume identity)} By Strong Subadditivity of von Neumann entropy, $f_T(A) = S_{\mathrm{vN}}(T; A)$ on $2^J$ is symmetric ($f_T(A) = f_T(A^c)$, $f_T(\emptyset) = f_T(J) = 0$) and submodular. Let
    \begin{equation}
        B(f_T) \;=\; \Bigl\{y \in \mathbb{R}^k :\; \sum_{j=1}^k y_j = 0,\;\; \sum_{j \in A} y_j \le f_T(A)\;\;\forall\,A \subseteq J\Bigr\}
        \label{eq:base_polyhedron}
    \end{equation}
    be its centrally symmetric base polyhedron, and $X B(f_T) = \{\sum_{j=1}^k y_j x_j : y \in B(f_T)\} \subset \mathbb{R}^d$ its spatial projection. Then
    \begin{equation}
        \Cent(T, X) \;=\; \frac{1}{2}\,V_1\!\bigl(X B(f_T)\bigr).
        \label{eq:base_polytope_v1}
    \end{equation}
    \item \emph{(Greenberger--Horne--Zeilinger [GHZ] reduction and tensor-product additivity)} For exact $\Calg$ ($\varepsilon = 0$) and $\Cent$: $\Cmode(\langle r \rangle_X, X) = W(X)\log_2 r$ [where $X B(f_{\langle r\rangle}) = (\log_2 r)(\conv X - \conv X)$], and $\Cmode(T_1 \otimes T_2, X_1 \sqcup X_2) = \Cmode(T_1, X_1) + \Cmode(T_2, X_2)$ [where $X B(f_{T_1 \otimes T_2}) = X_1 B(f_{T_1}) + X_2 B(f_{T_2})$]. By contrast, thresholded $\mathcal{I}_{\mathrm{alg},\varepsilon}$ ($0 < \varepsilon < 1$) is \emph{not guaranteed to be additive}: two identical matrices with $\sigma_1$-normalized spectrum $(1, t, \dots, t)$ ($m$ tail values, $\varepsilon < t < \sqrt{\varepsilon}$) each have threshold rank $1 + m$, whereas their Kronecker product has threshold rank $1 + 2m \ll (1 + m)^2$.
    \item \emph{(Output-state wire capacity bound)} If $T$ is generated by contracting a network $G = (V_{\mathrm{int}} \sqcup J, E)$ with bond dimensions $\{\chi_e\}_{e \in E}$ and vertex positions $\{x_v\}$, then
    \begin{equation}
        \Cent(T, X) \;\le\; \Calg(T, X) \;\le\; \sum_{e=(u,v) \in E} (\log_2 \chi_e)\,\|x_u - x_v\|_2.
        \label{eq:network_wire_bound}
    \end{equation}
    When external legs sit at severed bond midpoints $x_e = \frac{1}{2}(x_u + x_v)$, each cut bond contributes half-edge length $\frac{1}{2}\|x_u - x_v\|_2$ to each half-network. Moreover, for any $k$-leg tensor with per-leg bond cap $\chi$, $\mathcal{I}_{\mathrm{mode}}(T; A) \le \min(|A|, k - |A|)\log_2\chi \le \lfloor k/2\rfloor\log_2\chi$, yielding the general uniform bound $\Cmode(T, X) \le \lfloor k/2\rfloor W(X)\log_2\chi$.
\end{enumerate}
\end{proposition}

Note that Eq.~\eqref{eq:network_wire_bound} bounds the entanglement of the \emph{output state} $T$, not dense contraction arithmetic cost. Because $B(f_T) = -B(f_T)$ is centrally symmetric, $X \mapsto \Cent(T, X)$ is a seminorm on $\mathbb{R}^{d \times k}$, yielding an immediate testable consequence for rectangular probe deformations (proved in Appendix~\ref{app:proof_prop1}):

\begin{corollary}[Coordinate Seminorm and Cuboid Height Crossing]
\label{cor:cuboid_crossing}
For fixed nonzero $T$, $|\Cent(T, X) - \Cent(T, Y)| \le \Cent(T, X - Y)$ for all $X, Y \in \mathbb{R}^{d \times k}$. In particular, holding leg labeling, the unit $1 \times 1$ base square, and coordinate axes fixed, if $X(h) \in \mathbb{R}^{3 \times 8}$ places eight legs at the corners of a $1 \times 1 \times h$ rectangular cuboid ($h > 0$, $W(X(h)) = 2 + h$) and $S_z = S_{\mathrm{vN}}(T; A_z)$ denotes the bipartite entropy between the bottom ($z = 0$) and top ($z = h$) four-leg layers, then $\Cent(T, X(h_2) - X(h_1)) = |h_2 - h_1|\,S_z$, so $F(h) \equiv \Cent(T, X(h)) - (2 + h)$ satisfies
\begin{equation}
    F(h_2) - F(h_1) \;\le\; (S_z - 1)(h_2 - h_1) \qquad (h_2 > h_1).
    \label{eq:cuboid_lipschitz}
\end{equation}
Hence whenever $S_z < 1$, $F(h)$ is continuous and strictly decreasing: $F(h)$ can cross zero---equivalently, $\Cent(T, X(h))/W(X(h))$ can cross unity---at most once, and crosses at a unique height $h_* \in (h_1, h_2)$ if $F(h_1) > 0 > F(h_2)$ (without implying monotonicity of the normalized ratio $\Cent(T, X(h))/W(X(h))$ on arbitrary states).
\end{corollary}

Computationally, by Zaslavsky's theorem~\cite{Zaslavsky1975}, $k$ points in $\mathbb{R}^d$ admit at most $\sum_{j=0}^d \binom{k-1}{j} - 1$ nontrivial canonical hyperplane cuts ($63$ for $k = 8$ in $\mathbb{R}^3$; $36$ for $k = 9$ in $\mathbb{R}^2$), and lattice alignments reduce these to $51$ (3D cube corners), $28$ ($3 \times 3$ planar grid), and $22$ (3D regular octahedron). For all point sets of affine rank $\le 2$ and for 6-face 3D regular octahedra, we integrate directional chamber weights analytically in closed form (Appendix~\ref{app:square_weights}), giving zero directional sampling variance ($\mathrm{SE}_{\mathrm{dir}} = 0$).

\subsection{Conditional Coarea Crossover and Clifford Torus}
\label{subsec:coarea_crossover}
\label{subsec:clifford_torus}

Because any $k_L$-leg tensor with per-leg bond cap $\chi_L$ satisfies the uniform bound
\[
    \Cent(T_L, X_L) \;\le\; \lfloor k_L / 2\rfloor\, W(X_L)\log_2\chi_L
\]
with $W(X_L) = \mathcal{O}(L)$, superlinear scaling on a 3D block $K_L = L K$ requires $k_L \log_2\chi_L$ to grow without bound, and achieving a nonzero $\Theta(L^2)$ leading term requires $k_L \log_2\chi_L = \Omega(L)$. Write $H_{\hat{u}, h}^- = \{x \in \mathbb{R}^3 : \langle \hat{u}, x\rangle \le h\}$ for the half-space and $\Pi_{\hat{u}, h} = \{x \in \mathbb{R}^3 : \langle \hat{u}, x\rangle = h\}$ for its boundary hyperplane (proof in Appendix~\ref{app:proof_coarea}):

\begin{theorem}[Conditional Intrinsic-Volume Crossover on Closed Block Boundaries]
\label{thm:coarea_crossover}
Let $K \subset \mathbb{R}^3$ be a compact convex body with piecewise-$C^1$ boundary $\Sigma = \partial K$, scaled to $K_L = L K$ ($\Sigma_L = \partial K_L$), and let $\{T_L\}$ be states supported on finite sets $X_L \subset \Sigma_L$ whose convex hulls approximate $K_L$ in first intrinsic volume, $V_1(K_L) - V_1(\conv X_L) = o(L)$:
\begin{enumerate}
    \item \emph{(Macroscopic GHZ regime)} If $\mathcal{I}(T_L; X_L \cap H_{\hat{u}, h}^-) = m_0 + r_L(\hat{u}, h)$ for every hyperplane $\Pi_{\hat{u}, h}$ separating points of $X_L$, with $\mathbb{E}_{\hat{u}}\int |r_L(\hat{u}, h)|\,dh = o(L)$, then
    \begin{equation}
        \Cmode(T_L, X_L) \;=\; m_0\,L\,V_1(K) + o(L).
        \label{eq:coarea_v1}
    \end{equation}
    \item \emph{(Continuum 3D surface area-law regime)} If $\mathcal{I}(T_L; X_L \cap H_{\hat{u}, h}^-) = \sigma_{\mathrm{ent}}\,\mathcal{H}^1(\Sigma_L \cap \Pi_{\hat{u}, h}) + r_L(\hat{u}, h)$ with integrated remainder $\mathbb{E}_{\hat{u}}\int |r_L(\hat{u}, h)|\,dh = o(L^2)$, then
    \begin{equation}
        \Cmode(T_L, X_L) \;=\; \frac{\pi}{2}\,\sigma_{\mathrm{ent}}\,\Area_2(\Sigma_L) + o(L^2) \;=\; \pi\,\sigma_{\mathrm{ent}}\,L^2\,V_2(K) + o(L^2).
        \label{eq:coarea_v2}
    \end{equation}
\end{enumerate}
\end{theorem}

In 2D, by contrast, $\Sigma_L = \partial K_L$ is a 1D curve intersected in $\mathcal{H}^0(\Sigma_L \cap \Pi_{\hat{u}, h}) = 2$ points by almost every line passing through the interior of $K_L$, so both 2D GHZ and 2D short-range boundary area-law states scale as $\Theta(L)$.

To eliminate corner coordination deficits while preserving unit Euclidean length on nearest-neighbor periodic bonds, we embed $\prod_{a=1}^d \mathbb{Z}_{L_a}$ ($L_a \ge 2$) into $\mathbb{R}^{2d}$:
\begin{equation}
    \Phi(n_1, \dots, n_d) \;=\; \bigoplus_{a=1}^{d} R_a \left(\cos\frac{2\pi n_a}{L_a},\; \sin\frac{2\pi n_a}{L_a}\right) \in \mathbb{R}^{2d},
    \qquad R_a \;=\; \frac{1}{2\sin(\pi / L_a)}.
    \label{eq:clifford_embedding}
\end{equation}

\begin{theorem}[Unit-Chord Equivariant Clifford Torus Cost]
\label{thm:clifford_torus}
Under $\Phi: \prod_{a=1}^d \mathbb{Z}_{L_a} \to \mathbb{R}^{2d}$ in Eq.~\eqref{eq:clifford_embedding} (proof in Appendix~\ref{app:proof_clifford}):
\begin{enumerate}
    \item Every nearest-neighbor bond (including wrap-around bonds) has Euclidean chord length $\|\Phi(n + \hat{e}_a) - \Phi(n)\|_2 = 1$ (non-nearest-neighbor chords are shorter than graph geodesics for $L_a \ge 4$, e.g.\ $\sqrt{2} < 2$ at graph distance $2$ on $L_a = 4$, so $\Phi$ is a nearest-neighbor unit-chord embedding rather than a global graph isometry).
    \item Cyclic lattice translations $\prod_{a=1}^d \mathbb{Z}_{L_a}$ act transitively via orthogonal rotations in $\mathrm{SO}(2)^d \subset \mathrm{SO}(2d)$, making every site an extreme vertex of $\conv(\mathrm{Im}\,\Phi)$.
    \item The exact 1-bit convex-hull cost of the full periodic grid is
    \begin{equation}
        W\!\left(\Phi\!\left(\mathbb{Z}_{L_1} \times \cdots \times \mathbb{Z}_{L_d}\right)\right) \;=\; \frac{1}{2}\sum_{a=1}^{d} L_a.
        \label{eq:W_clifford}
    \end{equation}
\end{enumerate}
\end{theorem}

\section{Exact Contractions and Stratified Compressibility}
\label{sec:exact_benchmarks}

\subsection{Boltzmann Factorization and Reference States}
\label{subsec:boltzmann_network}

For the zero-field Ising Hamiltonian $H(\bm{\sigma}) = -\sum_{e=(u,v) \in E} J_e \sigma_u \sigma_v$ ($\sigma_v \in \{\pm 1\}$) at inverse temperature $\beta$ on $\Lambda = (V, E)$, we factor each bond matrix $B_e[s_u, s_v] = \exp[\beta J_e (1 - 2s_u)(1 - 2s_v)]$ ($s \in \{0, 1\}$) as $B_e = L_e R_e^\top$ in a fixed orthogonal-column gauge:
\begin{equation}
    L_e \;=\; \begin{pmatrix} \sqrt{\cosh|\beta J_e|} & \sqrt{\sinh|\beta J_e|} \\ \sqrt{\cosh|\beta J_e|} & -\sqrt{\sinh|\beta J_e|} \end{pmatrix},
    \qquad
    R_e \;=\; L_e \begin{pmatrix} 1 & 0 \\ 0 & \operatorname{sgn}(\beta J_e) \end{pmatrix}.
    \label{eq:bond_factor}
\end{equation}
Here the columns of $L_e$ are mutually orthogonal (with squared norms $2\cosh|\beta J_e|$ and $2\sinh|\beta J_e|$, hence orthogonal-column rather than unit-norm isometric maps), and for $J_e < 0$, $R_e$ differs from $L_e$ by the orthogonal Pauli-$Z$ matrix $\mathrm{diag}(1, -1)$. Internal bond legs sit at midpoints $x_e = \frac{1}{2}(x_u + x_v)$ and open spin probes at $x_v$. Full contractions match brute-force $\ln Z(\beta)$ to $|\Delta \ln Z| < 10^{-14}$ for $N \le 18$.

Four analytical reference states---three on $8$ external legs [$2\mathrm{D}\;5^2$ perimeter probes ($W = 8$) and $3\mathrm{D}\;3^3$ corners ($W = 6$)] and one on the $4$-leg 2D diamond---anchor $\Cent(T, X) / W(X)$: (1)~zero-field $\mathbb{Z}_2$-symmetric GHZ $(|0\rangle^{\otimes 8} + |1\rangle^{\otimes 8})/\sqrt{2}$ gives $\Cent / W = 1.0000$; (2)~a single field-pinned broken branch $|0\rangle^{\otimes 8}$ gives $0.0000$; (3)~four crossing antipodal Bell pairs give $\Cent / W = 1 + \sqrt{2} \approx 2.4142$ in 2D and $4/\sqrt{3} \approx 2.3094$ in 3D (demonstrating $\Cent / W > 1$ without frustration); and (4)~on the $4$-leg 2D diamond ($W = \sqrt{2}L$), one GHZ bit tensored with four 1-bit corner loops of length $L/\sqrt{2}$ gives $\Cent / W = 3.0000$ ($2.0000$ for pure CDL loops).

\subsection{Thermal Locking and Probe-Geometry Counterfactual}
\label{subsec:thermal_sweep}
\label{subsec:pbc_results}

\begin{figure}[t!]
    \centering
    \includegraphics[width=\textwidth]{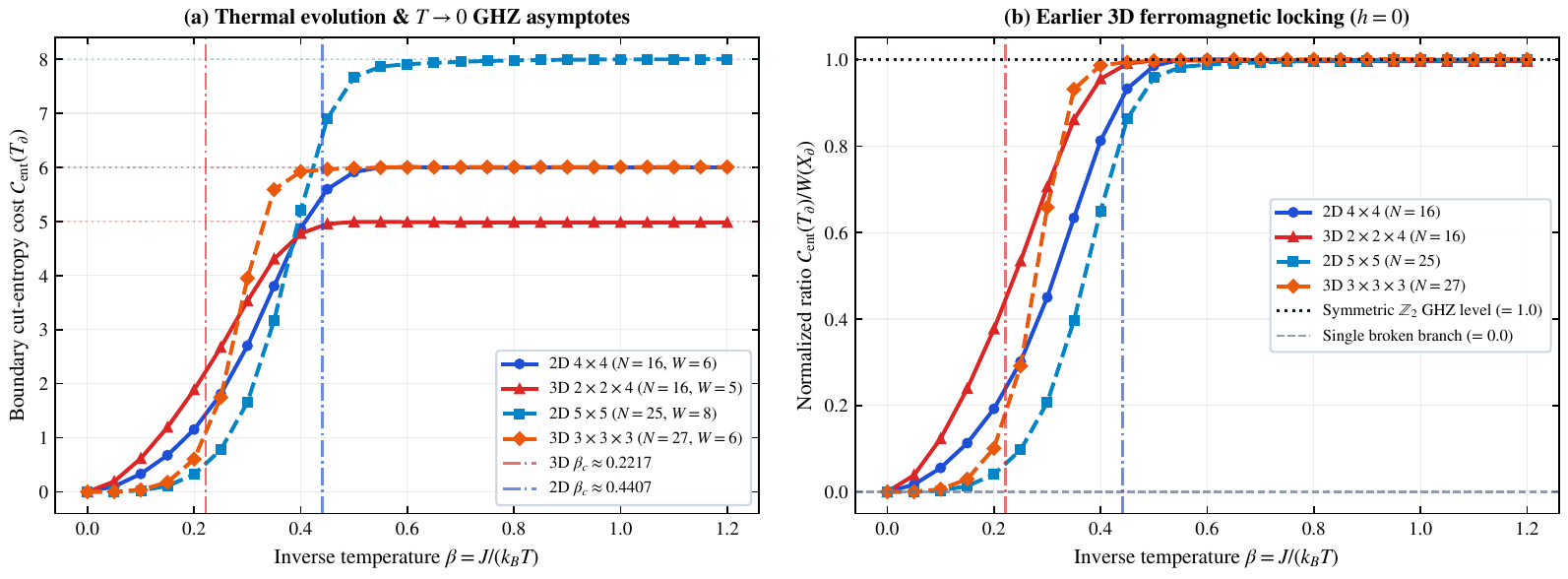}
    \caption{Thermal evolution of $\Cent(T_\partial)$ for exact zero-field ($h = 0$) open-boundary Ising tensors $T_\partial(\beta)$ on $k = 8$ boundary/corner probes. \textbf{(a)}~Absolute cost $\Cent(T_\partial)$ (exact planar chamber weights in 2D; $8192$ radial-integrated spherical directions in 3D), converging from $0$ at $\beta = 0$ to the symmetric GHZ asymptotes $W(X_\partial) \in \{5, 6, 8\}$. \textbf{(b)}~Normalized ratio $\Cent(T_\partial) / W(X_\partial)$ relative to the symmetric GHZ level ($1.0$) and single broken branch ($0.0$).}
    \label{fig:fig2}
\end{figure}

\begin{figure}[t!]
    \centering
    \includegraphics[width=\textwidth]{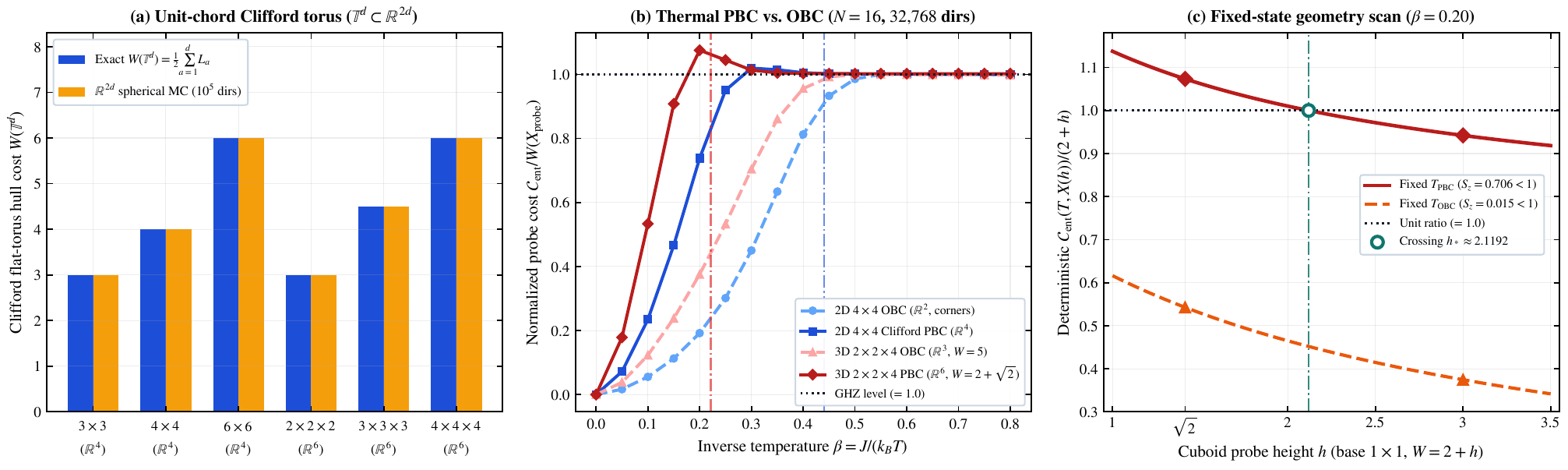}
    \caption{Unit-chord Clifford flat-torus periodic embeddings ($\mathbb{T}^d \hookrightarrow \mathbb{R}^{2d}$) and fixed-state cuboid geometry scan. \textbf{(a)}~Exact $W(\mathbb{T}^d) = \frac{1}{2}\sum_{a=1}^d L_a$ versus $10^5$-direction spherical Monte Carlo estimates in $\mathbb{R}^4$ and $\mathbb{R}^6$. \textbf{(b)}~Matched $N = 16$ eight-probe thermal curves between OBC in $\mathbb{R}^d$ and Clifford PBC in $\mathbb{R}^{2d}$ ($32{,}768$ spherical directions; $3\mathrm{D}\;2 \times 2 \times 4$ probes form a $1 \times 1 \times 3$ cuboid with exact $W = 5$ in OBC and an orthogonal $1 \times 1 \times \sqrt{2}$ cuboid with exact $W = 2 + \sqrt{2}$ in $\mathbb{R}^6$ PBC). \textbf{(c)}~Deterministic numerical evaluation of $\Cent(T, X(h))/(2 + h)$ across $1 \times 1 \times h$ cuboids ($h \in [1, 3.5]$) for fixed $3\mathrm{D}\;2 \times 2 \times 4$ states at $\beta = 0.20$: diamonds and triangles mark the $2 \times 2$ counterfactual endpoints at $h = \sqrt{2}$ and $h = 3$ ($1.073375 \to 0.942035$ on fixed $T_{\mathrm{PBC}}$; $0.542726 \to 0.374611$ on fixed $T_{\mathrm{OBC}}$), and the open circle marks the estimated crossing height $h_* \approx 2.1192$, whose uniqueness follows from Corollary~\ref{cor:cuboid_crossing}.}
    \label{fig:fig3}
\end{figure}

In zero field ($h = 0$), finite-volume Boltzmann weights preserve global $\mathbb{Z}_2$ symmetry, so $T_\partial(\beta)$ approaches the symmetric GHZ superposition as $\beta \to \infty$ (Fig.~\ref{fig:fig2}; on the scanned $\beta$ grid, 2D $4^2$ reaches a minor numerical maximum of $1.00117$ at $\beta = 0.60$ with no phase-transition significance, while 2D $5^2$ stays $\le 0.99992$). At $\beta = 0.35$, 3D $3^3$ reaches $93.16\%$ of $W(X_\partial)$ versus $39.58\%$ on 2D $5^2$.

Figure~\ref{fig:fig3} compares OBC against Clifford PBC at $N = 16$ (retaining forward plus wrap-around multigraph edges along $L_a = 2$ axes so $2 \times 2 \times 4$ PBC has $48$ unit-chord bonds). On $2 \times 2 \times 4$ PBC, the eight antipodal probes form an orthogonal $1 \times 1 \times \sqrt{2}$ cuboid in an isometric $\mathbb{R}^3 \subset \mathbb{R}^6$ subspace with exact $W(X_{\mathrm{PBC}}) = 2 + \sqrt{2} \approx 3.414214$, and the $32{,}768$-direction thermal scan peaks at $\Cent / W \approx 1.075$ near $\beta = 0.20$ [Fig.~\ref{fig:fig3}(b)]. Crucially, because OBC and PBC simultaneously alter bulk couplings \emph{and} probe coordinates $X(h)$ ($h = 3$ vs.\ $h = \sqrt{2}$ on a $1 \times 1 \times h$ cuboid), we perform a deterministic numerical evaluation of $\frac{1}{2}V_1(X(h) B(f_T))$ at $\beta = 0.20$ by projecting the greedy vectors from all $8! = 40{,}320$ permutations of $J$ into $\mathbb{R}^3$ (rounding projected coordinates to $12$ decimal places for deduplication; at most $8 \times 6 \times 2 = 96$ strict cuboid-corner projection orderings expose true extreme points) and applying Eq.~\eqref{eq:W_3d_steiner} [Fig.~\ref{fig:fig3}(c); $10$- vs.\ $13$-decimal deduplication sensitivity is $\le 4.22 \times 10^{-12}$ at the two PBC endpoints and $\le 1.30 \times 10^{-11}$ at the two OBC endpoints, cross-checked against $131{,}072$-direction spherical Monte Carlo]:
\begin{itemize}
    \item Fixing the \emph{OBC state} $T_{\mathrm{OBC}}$ ($S_z = 0.014891 < 1$): deterministic $\Cent / W = 0.374611$ at $h = 3$ (MC $0.3752 \pm 0.0003$) versus $0.542726$ at $h = \sqrt{2}$ (MC $0.5427 \pm 0.0006$).
    \item Fixing the \emph{PBC state} $T_{\mathrm{PBC}}$ ($S_z = 0.705697 < 1$): deterministic $\Cent / W = 0.942035 < 1$ at $h = 3$ (MC $0.9411 \pm 0.0003$) versus $1.073375 > 1$ at $h = \sqrt{2}$ (MC $1.0735 \pm 0.0009$).
\end{itemize}
Because $S_z = 0.705697 < 1$, Corollary~\ref{cor:cuboid_crossing} guarantees that $F(h) = \Cent(T_{\mathrm{PBC}}, X(h)) - (2 + h)$ decreases strictly, with secant slopes bounded above by $S_z - 1 \approx -0.2943$, so $F(h)$ crosses zero---and the normalized ratio $\Cent(T_{\mathrm{PBC}}, X(h)) / W(X(h))$ crosses unity---at the unique cuboid height $h_* \approx 2.119176$. Holding $T_{\mathrm{PBC}}$ fixed and varying only $X(h)$ moves $\Cent(T, X)/W(X)$ across unity, demonstrating directly that exceeding unity is a joint state-and-projection response rather than a standalone phase indicator.

\subsection{Tie-Break Audit and Stratified 128-Seed Compressibility}
\label{subsec:contraction_svd}

\begin{table}[t!]
    \centering
    \caption{Exact contraction metrics and deterministic-weight mid-cut costs for matched and near-matched ($25$ vs.\ $27$) 2D ($L_x \times L_y$) and 3D ($L_x \times L_y \times L_z$) frustrated $\pm J$ instances ($\beta = 0.85$, seed $777$). Here $W = W(\Lambda)$ is the global 1-bit hull cost, $\mathrm{MAC}_{\mathrm{sw}}$ and $\mathrm{MAC}_{\mathrm{gr}}$ count dense tensor-contraction multiply-accumulate operations ($\sum_{\text{steps}} 2^{k_{\mathrm{distinct}}}$; $34{,}263{,}936$ for $3 \times 3 \times 4$ greedy), and $k_{\mathrm{cut}}$, $W_{\mathrm{cut}}$, $\Cent(T_L)$, $S_{\mathrm{tr}}$ denote mid-cut leg count, 1-bit hull cost, half-slab cut-entropy cost, and transverse bisection entropy.}
    \label{tab:table1}
    \footnotesize
    \setlength{\tabcolsep}{3.4pt}
    \begin{tabular}{llrrrrrrrrr}
        \toprule
        Group & Lattice & $N$ & $W$ & $k_{\max}$ & $\mathrm{MAC}_{\mathrm{sw}}$ & $\mathrm{MAC}_{\mathrm{gr}}$ & $k_{\mathrm{cut}}$ & $W_{\mathrm{cut}}$ & $\Cent(T_L)$ & $S_{\mathrm{tr}}$ \\
        \midrule
        $N=12$    & $3 \times 4$          & 12 & 5.0  & 4  & $324$       & $528$              & 3 & 2.00 & 1.201 & 0.792 \\
                  & $2 \times 2 \times 3$ & 12 & 4.0  & 6  & $1{,}096$   & $1{,}040$          & 4 & 2.00 & 1.457 & 0.847 \\
        \midrule
        $N=16$    & $4 \times 4$          & 16 & 6.0  & 5  & $932$       & $752$              & 4 & 3.00 & 2.157 & 0.876 \\
                  & $2 \times 2 \times 4$ & 16 & 5.0  & 6  & $1{,}864$   & $7{,}168$          & 4 & 2.00 & 1.892 & 0.979 \\
        \midrule
        $N=18$    & $3 \times 6$          & 18 & 7.0  & 4  & $580$       & $688$              & 3 & 2.00 & 1.835 & 0.918 \\
                  & $2 \times 3 \times 3$ & 18 & 5.0  & 9  & $9{,}032$   & $8{,}576$          & 6 & 3.00 & 2.767 & 1.202 \\
        \midrule
        $25/27$   & $5 \times 5$          & 25 & 8.0  & 6  & $3{,}428$   & $2{,}784$          & 5 & 4.00 & 2.398 & 0.262 \\
                  & $3 \times 3 \times 3$ & 27 & 6.0  & 13 & $230{,}792$ & $662{,}528$        & 9 & 4.00 & \textbf{4.082} & 1.180 \\
        \midrule
        $N=36$    & $6 \times 6$          & 36 & 10.0 & 7  & $10{,}980$  & $6{,}880$          & 6 & 5.00 & 3.305 & 0.653 \\
                  & $3 \times 3 \times 4$ & 36 & 7.0  & 13 & $435{,}592$ & $3.43 \times 10^7$ & 9 & 4.00 & \textbf{4.543} & 1.482 \\
        \bottomrule
    \end{tabular}
\end{table}

\begin{figure}[t!]
    \centering
    \includegraphics[width=\textwidth]{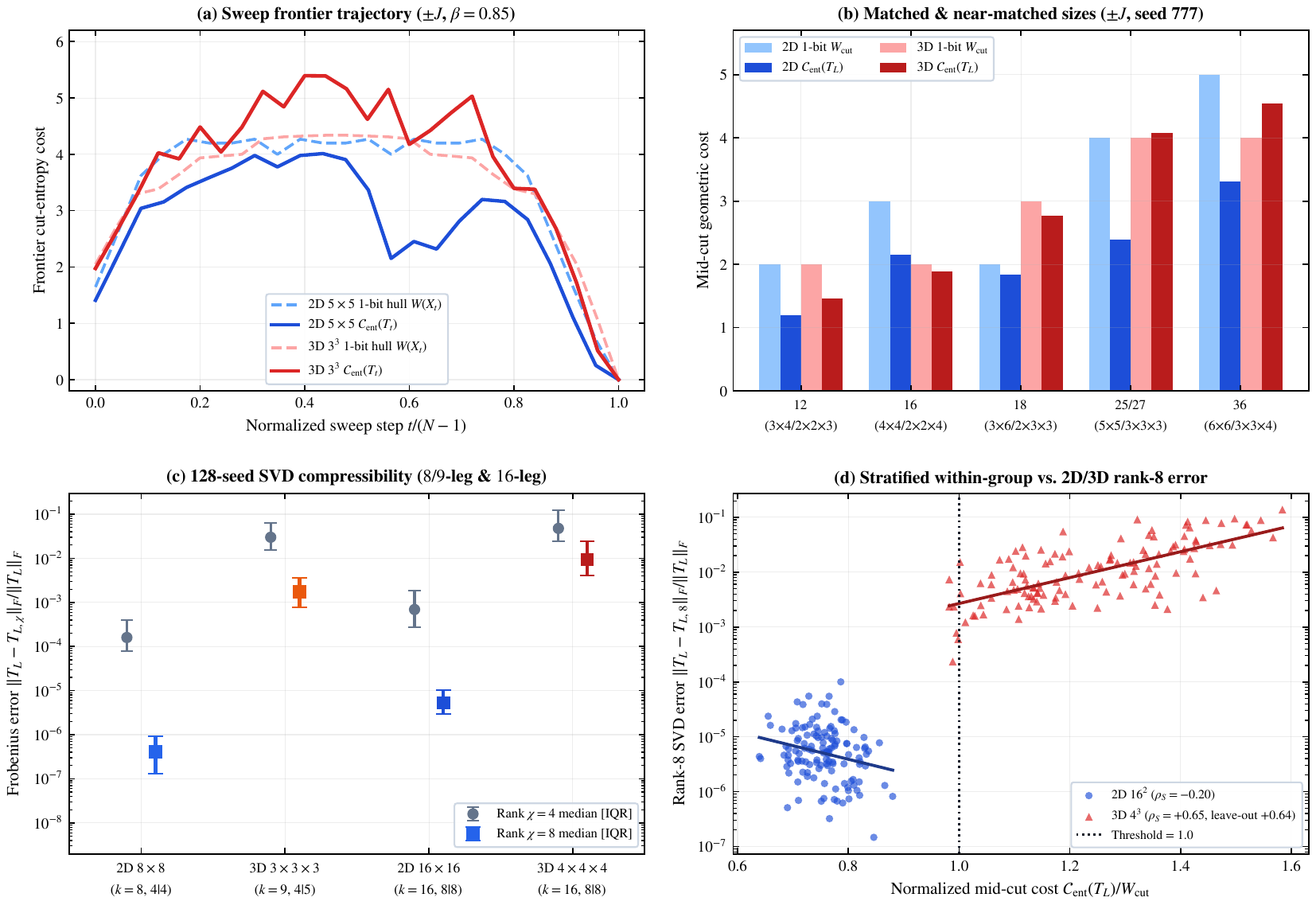}
    \caption{Contraction frontier costs and stratified 128-seed SVD compressibility ($\pm J$, $p = 0.50, \beta = 0.85$). \textbf{(a)}~Plane-sweep frontier cost $\Cent(T_t)$ versus $W(X_t)$ on 2D $5^2$ and 3D $3^3$ (seed $777$). \textbf{(b)}~Deterministic-weight mid-cut costs across matched and near-matched ($25/27$) sizes. \textbf{(c)}~Categorical comparison of 128-seed median rank-$\chi$ ($\chi = 4, 8$, bars denote interquartile ranges $[\mathrm{Q}_{25}, \mathrm{Q}_{75}]$) relative Frobenius truncation errors on $2\mathrm{D}\;8^2$, $3\mathrm{D}\;3^3$, $2\mathrm{D}\;16^2$ ($k = 16, 8\mid 8$), and $3\mathrm{D}\;4^3$ ($k = 16, 8\mid 8$). \textbf{(d)}~Stratified within-group log-linear trends and Spearman correlations $\rho_S$ of rank-$8$ error against $\Cent(T_L)/W_{\mathrm{cut}}$ on $2\mathrm{D}\;16^2$ ($\rho_S = -0.20$) and $3\mathrm{D}\;4^3$ ($\rho_S = +0.65$; leave-target-cut-out $+0.64$).}
    \label{fig:fig4}
\end{figure}

Table~\ref{tab:table1} and Figs.~\ref{fig:fig4}(a,b) track intermediate tensors along exact contractions. Note that mid-cut Frobenius tail error $\|T_L - T_{L,\chi}\|_F / \|T_L\|_F$ measures half-slab state compressibility: for identical halves ($T_R = T_L$) in a common real gauge, SVD orthogonality gives the squared relative Frobenius tail as the relative partition-function error $|\Delta Z|/Z$, though this identity need not hold for general asymmetric halves. On seed-$777$ $3^3$ ($k_{\mathrm{cut}} = 9$), constructing balanced $4\mid 5$ and $5\mid 4$ splits directly from the returned cut-bond midpoint coordinates along \emph{both} transverse axes ($12$ splits total) yields rank-$8$ Frobenius errors spanning $4.254 \times 10^{-4}$ to $2.961 \times 10^{-3}$ along Axis~1 (containing the default coordinate-sorted split $4.254 \times 10^{-4}$) and $6.654 \times 10^{-4}$ to $1.172 \times 10^{-3}$ along Axis~2, more than $4{,}905$ ($\approx 4{,}906$) times larger than 2D $8^2$ seed $777$ ($8.671 \times 10^{-8}$) across all $12$ splits.

To evaluate statistical distributions and predictive associations free of odd-leg tie-breaking, Figs.~\ref{fig:fig4}(c,d) analyze $128$ disorder realizations per geometry at $p = 0.50, \beta = 0.85$ (using base seeds $s \in [777, 904]$ with distinct offsets $+0, +10{,}000, +20{,}000, +30{,}000$ for $2\mathrm{D}\;8^2$, $3\mathrm{D}\;3^3$, $2\mathrm{D}\;16^2$, and $3\mathrm{D}\;4^3$, respectively, contracted via C-order bit-verified layer transfer matching direct spin enumeration to $< 3.4 \times 10^{-15}$). Matching open-leg count and matrix shape ($k_{\mathrm{cut}} = 16$, $8\mid 8$ bisection, $256 \times 256$ matrix; note that total spin count $256$ vs.\ $64$, half-slab depth $8$ vs.\ $2$, and cut connectivity still differ, so this ratio compares the two given slab geometries rather than spatial dimension in isolation), median relative rank-$8$ Frobenius error is $5.31 \times 10^{-6}$ ($\mathrm{IQR}\;[2.92 \times 10^{-6}, 1.04 \times 10^{-5}]$) on $2\mathrm{D}\;16^2$ versus $9.41 \times 10^{-3}$ ($\mathrm{IQR}\;[4.14 \times 10^{-3}, 2.42 \times 10^{-2}]$) on $3\mathrm{D}\;4^3$---a median ratio of $1{,}772$ ($95\%$ bootstrap interval $[1{,}191, 2{,}747]$, with $100\%$ of all $128 \times 128$ cross-pairs having larger error in 3D; at $\chi = 16$, medians are $5.57 \times 10^{-9}$ vs.\ $9.41 \times 10^{-4}$).

Crucially, pooling $2\mathrm{D}\;16^2$ and $3\mathrm{D}\;4^3$ ($n = 256$) yields Spearman $\rho_S = 0.806$, \emph{but} a binary dimension label ($0 = \mathrm{2D}, 1 = \mathrm{3D}$) alone attains $\rho_S = 0.866$, showing that pooled correlation primarily reflects between-dimension separation. Stratifying by cut geometry [Fig.~\ref{fig:fig4}(d)] reveals three concrete findings:
\begin{enumerate}
    \item \textbf{Positive within-group signal on 2D membranes of 3D slabs:} Within $3\mathrm{D}\;4^3$ ($86$ canonical hyperplane cuts), $\Cent/W_{\mathrm{cut}}$ correlates positively with rank-$8$ error, $\rho_S = +0.649$ ($95\%$ bootstrap CI $[+0.517, +0.754]$), slightly exceeding maximum hyperplane-separable cut entropy $S_{\max}$ ($\rho_S = +0.598$, paired difference CI $[+0.002, +0.107]$) and comparable to the target $8\mid 8$ cut entropy $S_{\mathrm{SVD}}$ ($+0.640$, whose paired difference CI $[-0.098, +0.111]$ includes zero). Excluding the target $8\mid 8$ cut from the directional sum leaves $\rho_S = +0.639$ ($[+0.506, +0.748]$) for the $85$-cut leave-target-out average $\tilde{c}_{-\star}$. Because evaluating $\Cent$ already computes multiple cut spectra, it serves here strictly as an \emph{a posteriori} multi-directional diagnostic rather than a computational shortcut.
    \item \textbf{Structural cut-rank bound, matched depths, and position-resolved 2D cuts:} Within $2\mathrm{D}\;16^2$ ($15$ interval cuts, half-slab depth $h = 8$), $\rho_S = -0.200$ ($[-0.363, -0.034]$; leave-out $-0.151$; $-0.306$ on $2\mathrm{D}\;8^2$). For an open 2D strip $16 \times h$ of depth $h$, the central $8\mid 8$ bipartition crosses $h$ binary Ising bonds, so $\rank(M_{8\mid 8}) \le \min(256, 2^h)$ for every realization (whereas on a 3D $4 \times 4 \times h$ slab the central plane crosses $4h$ bonds, giving $\rank(M_{8\mid 8}) \le 256$ already at $h = 2$). The physical rank-$8$ error in 2D therefore vanishes identically for $h \le 3$, and its rank correlation is undefined. Across all depths with a nonzero residual on Batch~B ($3{,}300{,}000$--$3{,}300{,}127$ in 2D and $3{,}400{,}000$--$3{,}400{,}127$ in 3D at $\beta = 0.85$, reusing the same seed sequence across depths, so across-depth estimates are correlated), correlations are negative in 2D ($-0.216, -0.444, -0.356, -0.397, -0.309$ for $h = 4, 5, 6, 7, 8$)---including at the two matched depths $h = 4$ and $8$ where 3D is positive ($+0.737$ and $+0.734$; $+0.666$ at $h = 2$; leave-out $+0.652, +0.733, +0.726$ for $h = 2, 4, 8$, respectively). Resolving individual 2D interval cuts $m \mid (16 - m)$ ($m = 1, \dots, 15$) at $h = 8$ gives near-zero outer-bond correlation ($m = 1, 15$: spanning $-0.152$ to $+0.063$) and negative correlation at the midpoint $m = 8$ ($S(8) = S_{\mathrm{SVD}}$: $-0.265, -0.332, -0.249$ on training, Batch~A, and Batch~B). On $2\mathrm{D}\;16^2$ ($h = 8$, Batch~B), the leading four Schmidt probabilities contribute a median $99.9991\%$ of $S(8)$, showing that total entropy and the $\sim 10^{-6}$ rank-$8$ tail probe different parts of the spectrum (though spectral separation alone does not derive the negative sign, and viewing 3D $\mathrm{err}_8 \sim 10^{-2}$ as active multi-channel bulk entanglement remains an interpretation to be tested).
    \item \textbf{Evaluation on batches held out from fitting alongside uniform and axial baselines:} We fit $\log_{10}(\mathrm{err}_8) = a + b z$ on the $128$ training samples for each predictor and evaluate the fixed models (Table~\ref{tab:holdout_baselines}) on three $128$-seed batches held out from fitting (Batches~A, B, and C, with 2D/3D starting seeds $2{,}100{,}000/2{,}200{,}000$, $3{,}300{,}000/3{,}400{,}000$, and $4{,}500{,}000/4{,}600{,}000$, added sequentially as non-preregistered exploratory checks; Batches~A and B reuse quenched bonds at $\beta = 1.05$ against models re-fit on the $\beta = 1.05$ training ensemble). In 2D ($h = 8$), rank correlation remains negative at $\beta = 0.85$ ($-0.2651$, $-0.3095$, and $-0.4026$ on Batches~A, B, and C) and at $\beta = 1.05$ ($-0.2851$ on Batch~A, $-0.2523$ on Batch~B), whereas 3D ($h = 2$) remains positive at $\beta = 0.85$ ($+0.6890$, $+0.6665$, $+0.6829$) and $\beta = 1.05$ ($+0.6794$ and $+0.6549$; RMSE $0.501/0.457$ weighted and $0.499/0.455$ uniform vs.\ $0.688/0.593$ mean on Batches~A/B). On the fixed 3D cross section, several multi-cut averages give lower point estimates of test RMSE than target-cut entropy alone, with no consistent predictive advantage of geometric over uniform weights [paired weighted-minus-equal differences $+0.0055$, $+0.0051$, and $+0.0065$ across Batches~A--C, with $95\%$ fixed-model test-resample CIs $[+0.0003, +0.0105]$, $[-0.0007, +0.0113]$, and $[-0.0007, +0.0132]$, neither demonstrating a weighted advantage nor establishing formal equivalence]. The geometric weights specify the isotropic cut average $\Cent/W_{\mathrm{cut}}$ as leg positions or aspect ratios vary.
\end{enumerate}

\begin{table}[t!]
    \centering
    \caption{Test $\log_{10}(\mathrm{err}_8)$ RMSE on $3\mathrm{D}\;4^3$ ($\beta = 0.85, p = 0.50$, $128$ realizations per batch) across three exploratory batches held out from OLS fitting (trained once on seeds $30{,}777$--$30{,}904$; Batches~A, B, and C use seeds $2{,}200{,}000$--$2{,}200{,}127$, $3{,}400{,}000$--$3{,}400{,}127$, and $4{,}600{,}000$--$4{,}600{,}127$): training mean, target cut $S_{\mathrm{SVD}}$, maximum cut $S_{\max}$, geometry-weighted $86$-cut average $\Cent/W_{\mathrm{cut}}$, uniform $86$-cut average, $6$-cut axis-aligned average, and the three multi-cut averages omitting the target $8\mid 8$ cut.}
    \label{tab:holdout_baselines}
    \footnotesize
    \setlength{\tabcolsep}{4.0pt}
    \begin{tabular}{lrrrrrrl}
        \toprule
        Batch & Mean & $S_{\mathrm{SVD}}$ & $S_{\max}$ & Weighted & Uniform & Axial & Omit target (W / U / A) \\
        \midrule
        A & 0.506 & 0.391 & 0.373 & 0.351 & 0.345 & 0.346 & $0.355\;/\;0.346\;/\;0.372$ \\
        B & 0.437 & 0.353 & 0.348 & 0.333 & 0.327 & 0.321 & $0.337\;/\;0.329\;/\;0.348$ \\
        C & 0.555 & 0.428 & 0.419 & 0.400 & 0.393 & 0.389 & $0.406\;/\;0.395\;/\;0.425$ \\
        \bottomrule
    \end{tabular}
\end{table}

\section{HOTRG Diagnostics, 2D Gilt, and 3D Multi-\texorpdfstring{$\chi$}{chi} Flows}
\label{sec:rg_flow}

\subsection{Deterministic Block-Face Weights and Diagnostic \texorpdfstring{$\tilde{c}_n$}{c\_n}}
\label{subsec:rg_invariant}

To benchmark real-space coarse-graining up to $L = 64$ under deterministic single-threaded BLAS, we apply isotropic HOTRG~\cite{Xie2012HOTRG} to the unit-cell tensor $T^{(0)}$ of shape $2^{2d}$, placing the $2d$ legs of step-$n$ block $K_n = [-L_n/2, +L_n/2]^d$ ($L_n = 2^n$) at face centers $X^{(n)}$:
\begin{itemize}
    \item \textbf{2D diamond ($k = 4$):} $X^{(n)}_{\mathrm{2D}} = \{(\pm L_n/2, 0), (0, \pm L_n/2)\}$ has $W(X^{(n)}_{\mathrm{2D}}) = \sqrt{2}\,L_n$ ($90.51$ at $L = 64$), evaluated across all $6$ canonical cuts with exact planar chamber weights ($\mathrm{SE}_{\mathrm{dir}} = 0$).
    \item \textbf{3D regular octahedron ($k = 6$):} $X^{(n)}_{\mathrm{3D}} = \{(\pm L_n/2, 0, 0),\allowbreak\; (0, \pm L_n/2, 0),\allowbreak\; (0, 0, \pm L_n/2)\}$ has
    \begin{equation}
        W\!\left(X^{(n)}_{\mathrm{3D}}\right) \;=\; \frac{3\sqrt{2}\arccos(1/3)}{\pi}\,L_n \;\approx\; 1.662379\,L_n
        \label{eq:W_octahedron}
    \end{equation}
    ($106.39$ at $L = 64$), with exact closed-form weights across all $22$ canonical cuts via octahedron--cuboctahedron Steiner duality (Appendix~\ref{app:square_weights}).
\end{itemize}
Dividing by $W(X^{(n)})$ defines the scale-normalized block diagnostic
\begin{equation}
    \tilde{c}_n(\beta) \;\equiv\; \frac{\Cent\!\left(T^{(n)}(\beta),\, X^{(n)}\right)}{W\!\left(X^{(n)}\right)}.
    \label{eq:c_tilde_def}
\end{equation}
Our 3D merge constructs exact HOSVD Gram matrices in $\mathcal{O}(D^8)$ FLOPs and updates tensors in $\mathcal{O}(D^7\chi^4)$ FLOPs without forming $D^{10}$ arrays (Appendix~\ref{app:hotrg_3d}).

\subsection{2D Gilt Sensitivity and Locally Refined 3D Multi-\texorpdfstring{$\chi$}{chi} Peaks}
\label{subsec:gilt_2d}
\label{subsec:hotrg_3d_flow}

\begin{table}[t!]
    \centering
    \caption{Deterministic-weight coarse-graining flow of $\tilde{c}_n(\beta) =\allowbreak \Cent(T^{(n)}, X^{(n)}) /\allowbreak W(X^{(n)})$, block cost $\Cent(64)$ ($W = 90.51$ in 2D, $106.39$ in 3D), full bond-dimension tuple $\bm{D}(64)$ at $L = 64$, and local HOSVD step discarded spectral weight $\epsilon_{\mathrm{trunc}}(64)$ (in 2D Gilt-HOTRG, $\epsilon_{\mathrm{gilt}} = 3 \times 10^{-3}$ is applied at the end of each step, so $\epsilon_{\mathrm{trunc}}$ measures HOSVD projection loss on tensors already compressed at step $n - 1$, separate from terminal free-energy error in Table~\ref{tab:gilt_and_3dchi}).}
    \label{tab:table2}
    \footnotesize
    \setlength{\tabcolsep}{3.8pt}
    \begin{tabular}{llrrrrlr}
        \toprule
        Scheme & Regime ($\beta$) & $\tilde{c}_2(4)$ & $\tilde{c}_4(16)$ & $\tilde{c}_6(64)$ & $\Cent(64)$ & $\bm{D}(64)$ & $\epsilon_{\mathrm{trunc}}(64)$ \\
        \midrule
        2D Raw      & Disord.\ ($0.3400$)   & 1.137 & 1.160 & 1.161 & 105.07 & $12^4$      & $9.39 \times 10^{-6}$ \\
        ($\chi=12$) & Near-$T_c$ ($0.4000$) & 1.399 & 1.647 & 1.644 & 148.76 & $12^4$      & $2.09 \times 10^{-4}$ \\
                    & Crit.\ ($0.4407$)     & 1.472 & 2.080 & 2.510 & 227.21 & $12^4$      & $1.53 \times 10^{-2}$ \\
                    & Ordered ($0.4800$)    & 1.446 & 1.719 & 1.718 & 155.50 & $12^4$      & $4.31 \times 10^{-4}$ \\
                    & Ordered ($0.5400$)    & 1.319 & 1.361 & 1.361 & 123.21 & $12^4$      & $3.20 \times 10^{-5}$ \\
        \midrule
        2D Gilt     & Disord.\ ($0.3400$)   & 0.407 & 0.000 & \textbf{0.000} & 0.00   & $1^4$       & $0$ \\
        ($\chi=12$) & Near-$T_c$ ($0.4000$) & 1.051 & 0.283 & \textbf{0.000} & 0.00   & $1^4$       & $0$ \\
                    & Crit.\ ($0.4407$)     & 1.205 & 1.369 & \textbf{1.294} & 117.16 & $(5,5,4,4)$ & $4.43 \times 10^{-6}$ \\
                    & Ordered ($0.4800$)    & 1.232 & 1.109 & \textbf{1.000} & 90.51  & $2^4$       & $<10^{-20}$ \\
                    & Ordered ($0.5400$)    & 1.108 & 1.000 & \textbf{1.000} & 90.51  & $2^4$       & $0$ \\
        \midrule
        3D Raw      & Disord.\ ($0.1600$)   & 1.426 & 1.388 & 1.365 & 145.27 & $6^6$       & $7.90 \times 10^{-2}$ \\
        ($\chi=6$)  & Disord.\ ($0.1829$)   & 1.695 & 1.659 & 1.623 & 172.63 & $6^6$       & $1.07 \times 10^{-1}$ \\
                    & Crit.\ ($0.2217$)     & 2.159 & \textbf{2.474} & 1.134 & 120.62 & $6^6$       & $1.73 \times 10^{-2}$ \\
                    & Ordered ($0.2594$)    & 1.606 & 1.059 & 1.017 & 108.24 & $6^6$       & $1.13 \times 10^{-3}$ \\
                    & Ordered ($0.2900$)    & 1.194 & 1.031 & \textbf{1.009} & 107.35 & $6^6$       & $5.34 \times 10^{-4}$ \\
        \bottomrule
    \end{tabular}
\end{table}

\begin{table}[t!]
    \centering
    \caption{Top: 2D Gilt threshold sensitivity at $\chi = 12, L = 64$ showing $\tilde{c}_6$ at $\beta = 0.36$, $\beta_c^{\mathrm{2D}}$ ($1.29450$ at $\epsilon_{\mathrm{gilt}} = 3 \times 10^{-3}$, rounded to three decimals), and $\beta = 0.52$, critical bond tuple $\bm{D}(\beta_c^{\mathrm{2D}}, 64)$, and terminal relative free-energy error $|\Delta \ln Z| / \ln Z_{\mathrm{Kauf}}(64)$ against Kaufman's exact $64 \times 64$ torus solution. Bottom: 3D unfiltered HOTRG scaling across $\chi \in \{3, 4, 5, 6\}$, contrasting coarse ($\mathrm{crs}$, $\Delta\beta = 5 \times 10^{-3}$) versus locally refined ($\mathrm{ref}$, $\Delta\beta = 2 \times 10^{-5}$) sampled $L = 64$ maxima.}
    \label{tab:gilt_and_3dchi}
    \footnotesize
    \setlength{\tabcolsep}{4.8pt}
    \begin{tabular}{rrrrlr}
        \toprule
        $\epsilon_{\mathrm{gilt}}$ & $\tilde{c}_6(0.36)$ & $\tilde{c}_6(\beta_c^{\mathrm{2D}})$ & $\tilde{c}_6(0.52)$ & $\bm{D}(\beta_c^{\mathrm{2D}}, 64)$ & $|\Delta\ln Z|/\ln Z_{\mathrm{Kauf}}(64)$ \\
        \midrule
        $0$                & 1.293 & 2.510 & 1.444 & $12^4$      & $2.38 \times 10^{-6}$ \\
        $1 \times 10^{-3}$ & 0.000 & 1.693 & 1.000 & $6^4$       & $1.38 \times 10^{-5}$ \\
        $2 \times 10^{-3}$ & 0.000 & 1.493 & 1.000 & $5^4$       & $6.57 \times 10^{-5}$ \\
        $3 \times 10^{-3}$ & 0.000 & 1.294 & 1.000 & $(5,5,4,4)$ & $1.36 \times 10^{-4}$ \\
        $4 \times 10^{-3}$ & 0.000 & 1.086 & 1.000 & $(4,4,3,3)$ & $2.43 \times 10^{-4}$ \\
        $5 \times 10^{-3}$ & 0.000 & 0.949 & 1.000 & $3^4$       & $3.95 \times 10^{-4}$ \\
        $8 \times 10^{-3}$ & 0.000 & 0.462 & 1.000 & $2^4$       & $7.59 \times 10^{-4}$ \\
        \bottomrule
    \end{tabular}

    \vspace{6pt}
    \setlength{\tabcolsep}{4.2pt}
    \begin{tabular}{rrrrrrr}
        \toprule
        3D $\chi$ & $\tilde{c}_4(\beta_c^{\mathrm{3D}})$ & $\max\tilde{c}_6^{\mathrm{crs}}$ & $\beta_{\mathrm{pk}}^{\mathrm{crs}}$ & $\max\tilde{c}_6^{\mathrm{ref}}$ & $\beta_{\mathrm{pk}}^{\mathrm{ref}}$ & $\tilde{c}_6(0.28)$ \\
        \midrule
        $3$ & 1.002 & 1.002 & $0.210$ & 1.267 & $0.21066$ & 1.000 \\
        $4$ & 1.754 & 1.290 & $0.215$ & 1.927 & $0.21932$ & 1.000 \\
        $5$ & 2.235 & 2.088 & $0.220$ & 2.292 & $0.22098$ & 1.005 \\
        $6$ & 2.474 & 2.178 & $0.220$ & 2.622 & $0.22016$ & 1.010 \\
        \bottomrule
    \end{tabular}
\end{table}

\begin{figure}[t!]
    \centering
    \includegraphics[width=\textwidth]{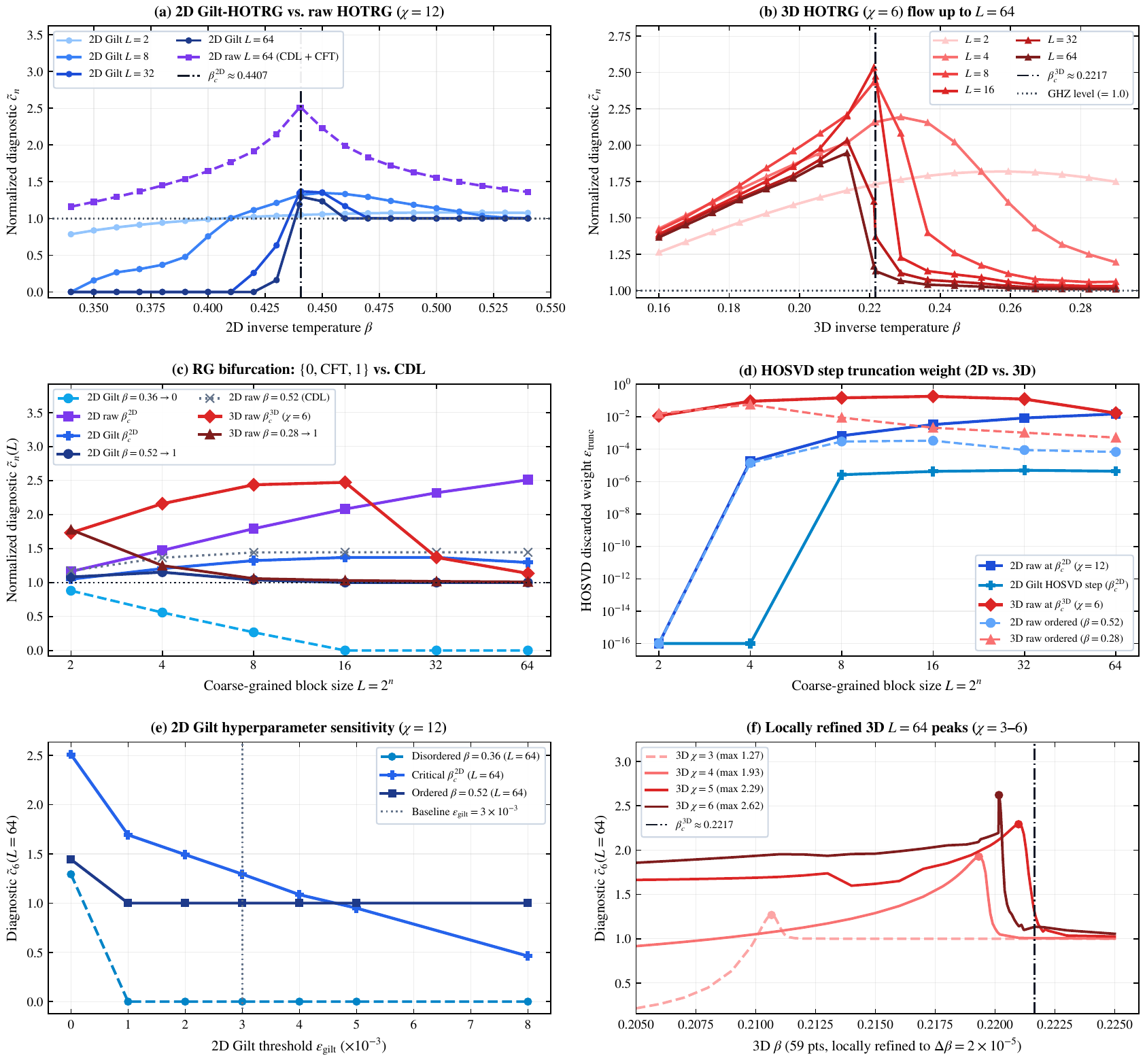}
    \caption{Coarse-graining behavior of $\tilde{c}_n(\beta) = \Cent(T^{(n)}, X^{(n)}) / W(X^{(n)})$ with deterministic block-face weights. \textbf{(a)}~2D Gilt-HOTRG ($\epsilon_{\mathrm{gilt}} = 3 \times 10^{-3}$, $\chi = 12$) versus unfiltered 2D HOTRG up to $L = 64$. \textbf{(b)}~3D symmetric-split HOTRG ($\chi = 6$, $L = 2 \to 64$). \textbf{(c)}~Scale trajectories across $L = 2^n \in [2, 64]$. \textbf{(d)}~Local HOSVD step discarded weight $\epsilon_{\mathrm{trunc}}(L)$ (excluding prior-step Gilt bond truncation). \textbf{(e)}~2D Gilt threshold sensitivity across $\epsilon_{\mathrm{gilt}} \in [0, 8 \times 10^{-3}]$ at $L = 64$. \textbf{(f)}~Locally refined ($59$ distinct $\beta$ points per curve, $\Delta\beta_{\min} = 2 \times 10^{-5}$, $\Delta\beta_{\max} = 5 \times 10^{-3}$) 3D HOTRG $L = 64$ pseudocritical peaks across $\chi \in \{3, 4, 5, 6\}$.}
    \label{fig:fig5}
\end{figure}

Tables~\ref{tab:table2}--\ref{tab:gilt_and_3dchi} and Fig.~\ref{fig:fig5} present the deterministic-weight RG results. In unfiltered 2D HOTRG ($\epsilon_{\mathrm{gilt}} = 0$), off-critical tensors stall on CDL plateaus ($\tilde{c}_6 = 1.161$ at $\beta = 0.34$; $1.444$ at $\beta = 0.52$). At $\beta = 0.52$, the diagonal-cut Schmidt probabilities of $T^{(6)}$ exhibit a twofold $\mathbb{Z}_2$ doublet $(0.46624, 0.46624)$ plus a fourfold CDL quartet $(0.01611 \times 4)$~\cite{GuWen2009}; 2D Gilt ($\epsilon_{\mathrm{gilt}} = 3 \times 10^{-3}$) suppresses third and fourth diagonal probabilities to $1.3 \times 10^{-23}$ and yields single-leg spectrum $(0.50013, 0.49987)$, bringing the measured cut spectra close to a $(2,2,2,2)$ GHZ doublet ($\tilde{c}_6 = 1.000$). At the two tested off-critical temperatures ($\beta = 0.36$ and $0.52$), $\tilde{c}_6$ remains stable near $0.000$ and $1.000$ across $\epsilon_{\mathrm{gilt}} \in [10^{-3}, 8 \times 10^{-3}]$, whereas the critical value $\tilde{c}_6(\beta_c^{\mathrm{2D}})$ decreases across the sampled thresholds from $1.693$ ($\epsilon_{\mathrm{gilt}} = 10^{-3}$) to $1.29450$ [$3 \times 10^{-3}$, anisotropic bond tuple $(5,5,4,4)$] and $0.462$ ($8 \times 10^{-3}$), while terminal $64^2$ Kaufman free-energy error increases from $2.38 \times 10^{-6}$ ($\epsilon_{\mathrm{gilt}} = 0$) to $1.36 \times 10^{-4}$ ($3 \times 10^{-3}$).

In 3D unfiltered HOTRG [Table~\ref{tab:gilt_and_3dchi} bottom and Fig.~\ref{fig:fig5}(f)], locally refining the temperature step from $\Delta\beta = 5 \times 10^{-3}$ down to $\Delta\beta = 2 \times 10^{-5}$ ($59$ distinct $\beta$ points per $\chi$) around each $L = 64$ peak reveals sharp narrow maxima whose sampled height grows systematically with bond cap---$1.267$ ($\chi = 3$), $1.927$ ($\chi = 4$), $2.292$ ($\chi = 5$), and $2.622$ ($\chi = 6$)---while the sampled peak location shifts non-monotonically between $\chi = 5$ ($0.22098$) and $\chi = 6$ ($0.22016$). Off criticality on the disordered side, $\chi = 6$ remains elevated across $\beta \in [0.16, 0.20]$ (spanning $\tilde{c}_6 \in [1.365, 1.792]$, with $\tilde{c}_6(0.20) = 1.792$ at $\chi = 6$ versus $0.102$ at $\chi = 3$ on the same grid), consistent with residual short-range correlations in unfiltered HOSVD rather than a barrier to modern entanglement-filtered 3D RG methods~\cite{Lyu2025PRE, Lyu2026PRB}. (Because degenerate HOSVD eigenspaces can exhibit $\sim 10^{-3}$--$10^{-2}$ sensitivity to multithreaded BLAS reductions near 3D phase boundaries, all archives lock single-threaded OpenMP/BLAS execution.)

\section{Cross-Section Scaling, 2D CFT Charge, and \texorpdfstring{$\pm J$}{+-J} Slabs}
\label{sec:cft_spinglass}

\subsection{Planar Mid-Cut Slabs and Exact-Polygon 2D CFT Calibration}
\label{subsec:cft_charge}

\begin{figure}[t!]
    \centering
    \includegraphics[width=\textwidth]{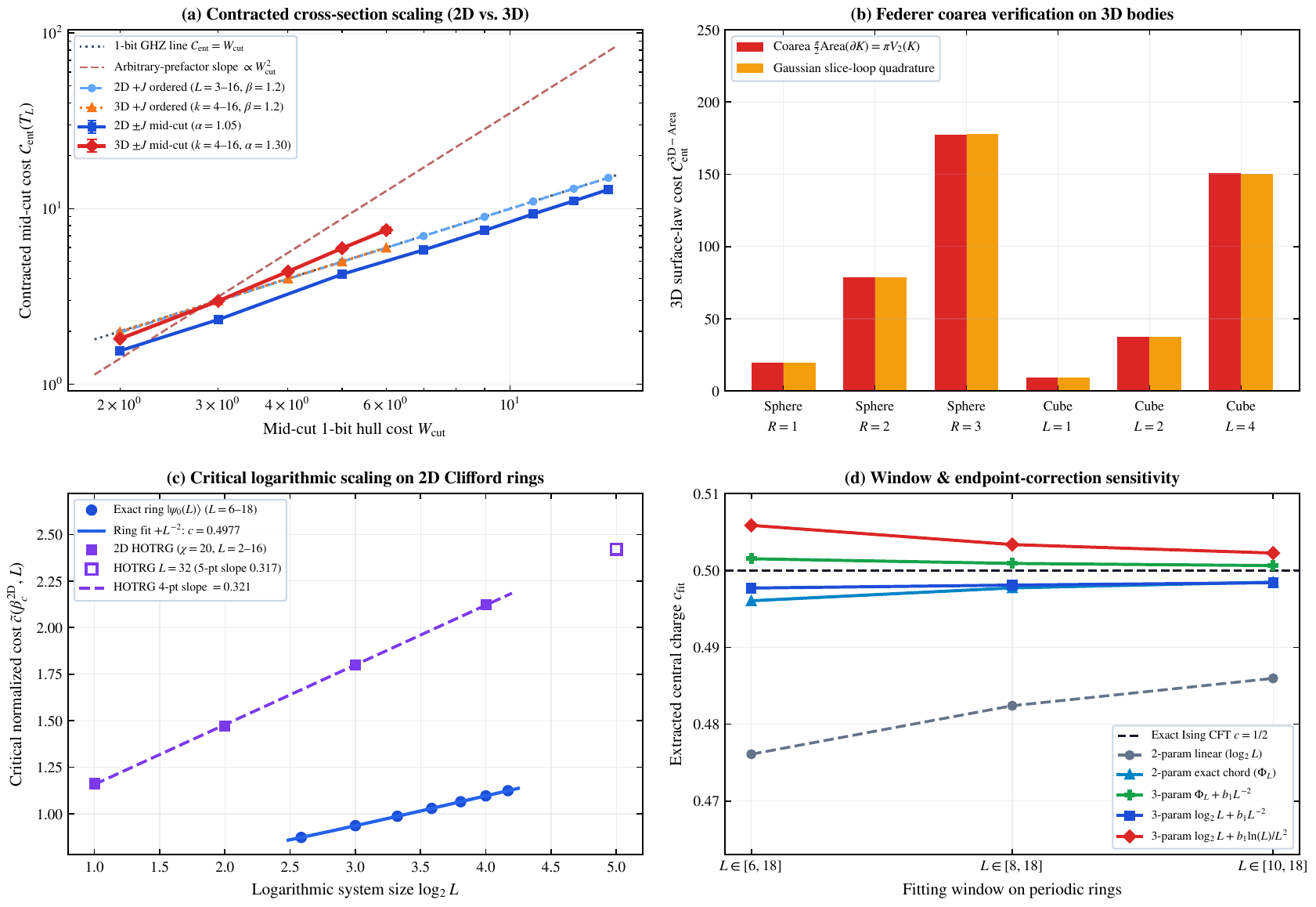}
    \caption{Half-slab cross-section scaling, 3D coarea quadrature, and 2D Ising CFT ring calibration. \textbf{(a)}~Contracted open half-slab mid-cut costs $\Cent(T_L, X_{\mathrm{cut}})$ versus $W_{\mathrm{cut}}$ across 2D $L \times L$ ($L \in \{3,\allowbreak 4,\allowbreak 6,\allowbreak 8,\allowbreak 10,\allowbreak 12,\allowbreak 14,\allowbreak 16\}$, depth $\lfloor(L+1)/2\rfloor$) and 3D slabs ($2^3$ depth $1$, and $2 \times 3^2, 3^3, 3 \times 4^2, 4^3$ depth $2$; $k_{\mathrm{cut}} = 4$--$16$, $W_{\mathrm{cut}} = 2$--$6$) for $+J$ ($\beta = 1.20$) and quenched $\pm J$ ($p = 0.50, \beta = 1.05, M = 60$, $\pm 2\,\mathrm{SE}$ bars), alongside $\Cent = W_{\mathrm{cut}}$ and an arbitrary-prefactor reference line $0.35\,W_{\mathrm{cut}}^2$. \textbf{(b)}~Geometric verification of Federer's coarea constant $\pi V_2(K)$ on 3D spheres and cubes. \textbf{(c)}~Exact-polygon $\tilde{c}_L$ on critical 2D rings ($L = 6$--$18$) and empirical $\chi = 20$ 2D HOTRG critical values ($L = 2$--$32$; 4-pt slope $0.321$, 5-pt slope $0.317$). \textbf{(d)}~Recovered central charge $c_{\mathrm{fit}}$ across three windows and all five regression models in Table~\ref{tab:cft_sensitivity}.}
    \label{fig:fig6}
\end{figure}

Figure~\ref{fig:fig6}(a) evaluates contracted open half-slab mid-cut tensors across 2D $L \in \{3,\allowbreak 4,\allowbreak 6,\allowbreak 8,\allowbreak 10,\allowbreak 12,\allowbreak 14,\allowbreak 16\}$ and five 3D cross sections ($2^3, 2 \times 3^2, 3^3, 3 \times 4^2, 4^3$). Note that these tensors live on planar open cross sections ($d - 1$ dimensions, with half-slab depth $2$ on $3^3$ and $4^3$) rather than the closed 3D block boundaries $\partial K_L$ assumed in Theorem~\ref{thm:coarea_crossover}, while Fig.~\ref{fig:fig6}(b) independently verifies the geometric coarea constant $\pi V_2(K)$ on closed 3D spheres and cubes. At $\beta = 1.20$ ($+J$), both 2D and 3D mid-cuts lie along the GHZ line $\Cent \approx W_{\mathrm{cut}}$. Under $\pm J$ disorder ($p = 0.50, \beta = 1.05, M = 60$), 2D mid-cuts stay below $W_{\mathrm{cut}}$ up to $L = 16$ ($12.84 \pm 0.10 < 15.0$, descriptive log-log slope $\alpha_{\mathrm{2D}} = 1.05$), whereas 3D mid-cuts exceed $W_{\mathrm{cut}}$ for $k_{\mathrm{cut}} \ge 9$ ($4.38 \pm 0.05 > 4.0$ on $3^3$; $7.55 \pm 0.14 > 6.0$ on $4^3$; descriptive 5-point slope $\alpha_{\mathrm{3D}} = 1.30$, 3-cube slope $1.29$).

On critical 2D periodic rings $S^1_L$ ($W(S^1_L) = L/2$), support-function differences yield a short closed-form weight proof and singularity-subtracted endpoint expansion (Appendix~\ref{app:proof_cft}):

\begin{theorem}[Exact Polygon Weights and Critical Conformal Slope on $S^1_L$]
\label{thm:cft_slope}
For any cyclic-translation-invariant normalized state $|\psi(L)\rangle \in (\mathbb{C}^d)^{\otimes L}$ on the unit-chord regular $L$-gon $S^1_L$ ($L \ge 3$) with contiguous $m$-site von Neumann entropy $S_L(m)$,
\begin{equation}
    \tilde{c}_L \;\equiv\; \frac{\Cent\!\left(|\psi(L)\rangle,\, S^1_L\right)}{W(S^1_L)}
    \;=\; \sum_{m=1}^{L-1} w_{m,L}\,S_L(m),
    \qquad
    w_{m,L} \;=\; \tan\!\left(\frac{\pi}{2L}\right)\sin\!\left(\frac{\pi m}{L}\right).
    \label{eq:exact_polygon_sum}
\end{equation}
Let $\Phi_L \equiv \sum_{m=1}^{L-1} w_{m,L}\log_2\!\bigl(\frac{L}{\pi}\sin\frac{\pi m}{L}\bigr)$, which satisfies the exact geometric expansion $\Phi_L = \log_2 L + \bigl(1 - \log_2\pi - \frac{1}{\ln 2}\bigr) + \frac{\pi^2}{12\ln 2}\frac{\ln L}{L^2} + \mathcal{O}(L^{-2})$. If a family of critical ground states obeys $S_L(m) = \frac{c}{3}\log_2\!\bigl(\frac{L}{\pi}\sin\frac{\pi m}{L}\bigr) + s_0 + \delta_L(m)$~\cite{Holzhey1994, CalabreseCardy2004, CardyCalabrese2010} with $\Delta_L \equiv \sum_{m=1}^{L-1} w_{m,L}\,\delta_L(m) \to 0$, then $\tilde{c}_L = \frac{c}{3}\Phi_L + s_0 + \Delta_L$; in particular, if $\Delta_L = \mathcal{O}(L^{-2})$ [whereas chord-singular lattice corrections $\delta_L(m) \propto (L\sin\frac{\pi m}{L})^{-2}$ contribute an additional $\mathcal{O}(\ln L / L^2)$ term to $\Delta_L$], then
\begin{equation}
    \tilde{c}_L \;=\; \frac{c}{3}\log_2 L \;+\; \left[s_0 + \frac{c}{3}\!\left(1 - \log_2\pi - \frac{1}{\ln 2}\right)\right]
    \;+\; \frac{c\,\pi^2}{36\ln 2}\,\frac{\ln L}{L^2} \;+\; \mathcal{O}(L^{-2}).
    \label{eq:cft_slope_theorem}
\end{equation}
\end{theorem}

\begin{table}[t!]
    \centering
    \caption{Extracted 2D critical Ising central charge $c_{\mathrm{fit}}$ (exact $c = 1/2$) across even periodic rings $L \in [L_{\min}, 18]$ for all five regression models: 2-parameter linear in $\log_2 L$, 2-parameter linear in exact polygon chord regressor $\Phi_L$, 3-parameter $\Phi_L + b_0 + b_1 L^{-2}$, 3-parameter $\log_2 L + b_0 + b_1 L^{-2}$, and 3-parameter $\log_2 L + b_0 + b_1 (\ln L)/L^2$.}
    \label{tab:cft_sensitivity}
    \footnotesize
    \setlength{\tabcolsep}{3.4pt}
    \begin{tabular}{lrrrrrr}
        \toprule
        Window & $N$ & $\log_2 L$ & $\Phi_L$ & $\Phi_L + b_1 L^{-2}$ & $\log_2 L + b_1 L^{-2}$ & $\log_2 L + b_1\frac{\ln L}{L^2}$ \\
        \midrule
        $L \in [6, 18]$  & 7 & $0.4761$ & $0.4960$ & $0.5015$ & $0.4977$ & $0.5059$ \\
        $L \in [8, 18]$  & 6 & $0.4824$ & $0.4977$ & $0.5009$ & $0.4981$ & $0.5034$ \\
        $L \in [10, 18]$ & 5 & $0.4860$ & $0.4985$ & $0.5006$ & $0.4984$ & $0.5023$ \\
        \bottomrule
    \end{tabular}
\end{table}

We obtain the dominant eigenvector $|\psi_0(L)\rangle$ of $\mathcal{T}_{\mathrm{sym}}(L, \beta_c^{\mathrm{2D}})$ across $L \in \{6,\allowbreak 8,\allowbreak 10,\allowbreak 12,\allowbreak 14,\allowbreak 16,\allowbreak 18\}$ via Lanczos iteration (maximum relative residual $4.75 \times 10^{-15}$ across all $L \le 18$; dense \texttt{eigh} difference $\le 5.10 \times 10^{-15}$ for $L \le 10$). Table~\ref{tab:cft_sensitivity} and Fig.~\ref{fig:fig6}(d) report all five regression models: two-parameter linear regression in $\Phi_L$ gives $c_{\mathrm{fit}} \in [0.4960, 0.4985]$, adding $+b_1 L^{-2}$ to $\Phi_L$ gives $[0.5006, 0.5015]$, and the two three-parameter $\log_2 L$ models on $L \ge 10$ span $[0.4984, 0.5023]$ (full 3-window $\times$ 5-model sensitivity range $[0.4761, 0.5059]$, quoted as a deterministic model-sensitivity interval rather than a statistical confidence band). In Fig.~\ref{fig:fig6}(c), unfiltered $\chi = 20$ 2D HOTRG gives empirical slope $0.321$ over $L \in [2, 16]$ and $0.317$ over all five points $L \in [2, 32]$ (at $L = 32$, $\tilde{c}_5 = 2.421$ remains far below the algebraic ceiling $2\log_2 20 \approx 8.644$; whether the $\approx 2c/3$ prefactor reflects independent bra/ket operator sectors remains a hypothesis for future TNR fixed-point study).

\subsection{Quenched \texorpdfstring{$\pm J$}{+-J} Diagnostics and 16-Leg Slab Scaling}
\label{subsec:spinglass_phase}

\begin{figure}[t!]
    \centering
    \includegraphics[width=\textwidth]{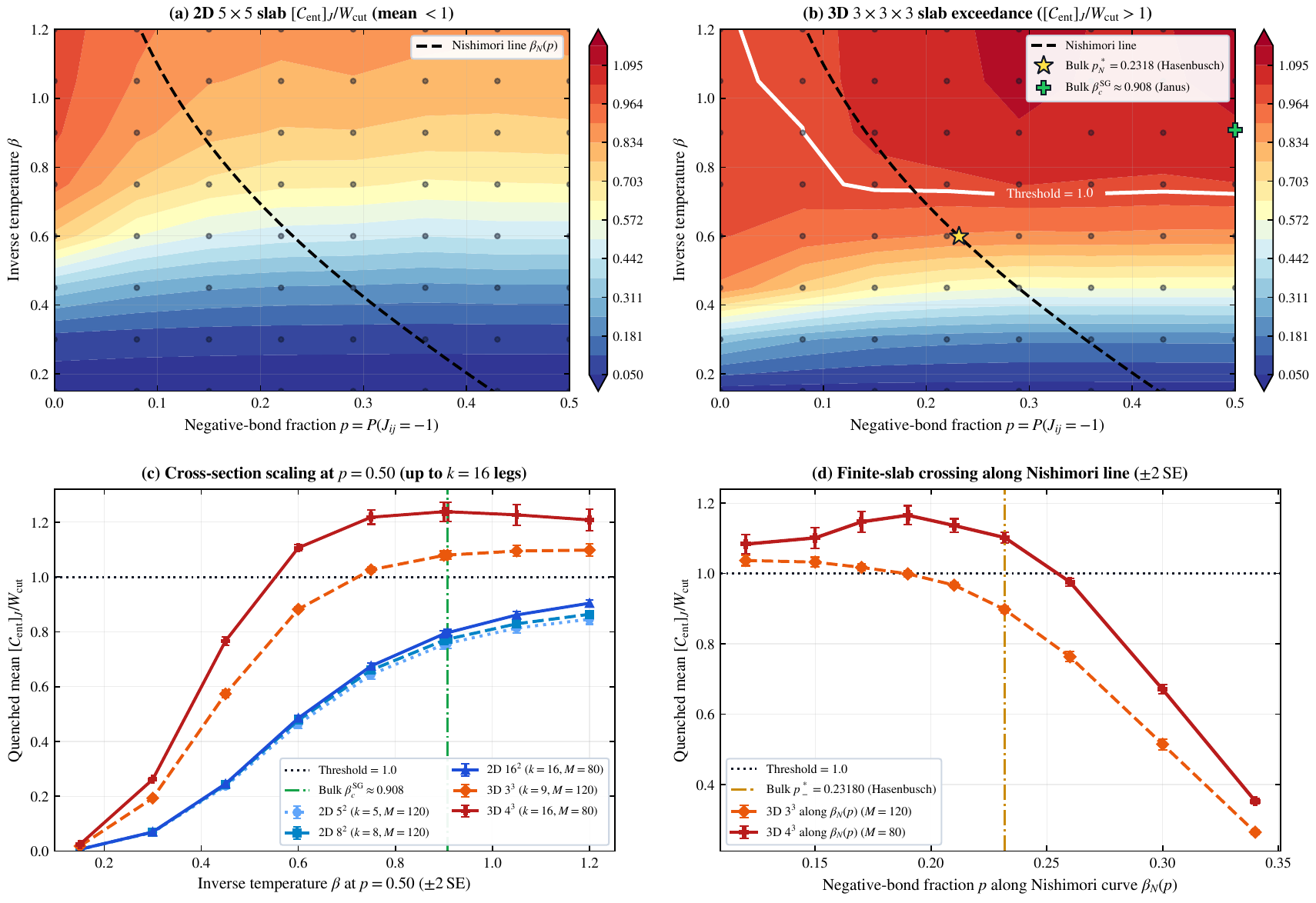}
    \caption{Finite-slab quenched $\pm J$ diagnostics $[\Cent(T_L)]_J / W_{\mathrm{cut}}$ using exact planar cut weights ($P(J_{ij} = -1) = p$; black dots in (a,b) mark the $8 \times 8$ discrete grid, with one deterministic evaluation at $p = 0$ and $M = 120$ disorder draws for $p > 0$; bars in (c,d) show $\pm 2\,\mathrm{SE}$). \textbf{(a)}~2D $5^2$ slab ($W_{\mathrm{cut}} = 4$). \textbf{(b)}~3D $3^3$ slab ($W_{\mathrm{cut}} = 4$), showing \texttt{Threshold = 1.0}, the Nishimori curve $\beta_N(p)$, bulk $p_-^* = 0.23180, \beta_N^* = 0.59909$~\cite{Hasenbusch2007Nishimori} (yellow star), and bulk $\beta_c^{\mathrm{SG}} \approx 0.908$~\cite{BaityJesi2013Janus} (green cross). \textbf{(c)}~Cross-section scaling at $p = 0.50$ (shared quenched bonds across $\beta$; $M = 120$ for $k \le 9$, $M = 80$ for $k = 16$). \textbf{(d)}~Independent per-$p$ batches along $\beta_N(p)$ for $3\mathrm{D}\;3^3$ ($M = 120$) and $3\mathrm{D}\;4^3$ ($M = 80$).}
    \label{fig:fig7}
\end{figure}

Figure~\ref{fig:fig7} maps $[\Cent(T_L)]_J / W_{\mathrm{cut}}$ across the $\pm J$ Edwards--Anderson plane~\cite{EdwardsAnderson1975} ($\pm 1\,\mathrm{SE}$ quoted in text, $\pm 2\,\mathrm{SE}$ plotted). The $8 \times 8$ main grid comprises $13{,}456$ half-slab evaluations ($2 \times 8 \times [1 + 7 \times 120]$, reusing quenched bonds across $\beta$ at fixed $p$, so $13{,}456$ counts $(p,\beta)$ tensor evaluations rather than independent bond draws), supplemented by $16$-leg scaling at $p = 0.50$ and independent per-$p$ batches along $\beta_N(p)$ [Figs.~\ref{fig:fig7}(c,d)]:
\begin{enumerate}
    \item \textbf{2D versus 3D cross-section behavior at $p = 0.50$:} At $\beta = \beta_c^{\mathrm{SG}} \approx 0.908$, 2D sample means are $0.758 \pm 0.009$ ($5^2, M = 120$), $0.773 \pm 0.006$ ($8^2, M = 120$), and $0.797 \pm 0.006$ ($16^2, M = 80$, $0/80 > 1$), rising at $\beta = 1.20$ to $0.846 \pm 0.009$ ($0/120 > 1$), $0.864 \pm 0.006$ ($0/120 > 1$, max $0.996$), and $0.904 \pm 0.006$ ($4/80 = 5.0\% > 1$, max $1.096$), consistent with strong planar cancellation and $T_c^{\mathrm{SG,2D}} = 0$~\cite{MorgensternBinder1980, HartmannYoung2001, ParisenToldin2010}. By contrast, 3D $3^3$ ($M = 120$) reaches $1.080 \pm 0.008$ at $\beta = 0.908$ ($92/120 = 76.7\% > 1$) and $1.098 \pm 0.011$ at $\beta = 1.20$ ($96/120 = 80.0\% > 1$), while 3D $4^3$ ($M = 80$) climbs to $1.238 \pm 0.017$ at $\beta = 0.908$ ($78/80 = 97.5\% > 1$) and $1.208 \pm 0.020$ at $\beta = 1.20$ ($77/80 = 96.2\% > 1$).
    \item \textbf{Exact kinematic Bell-pair upper bounds:} For any centrally symmetric $k$-qubit point set $X$ (allowing one central site when $k$ is odd), every cut satisfies $S_{\mathrm{vN}}(A) \le \min(|A|, k - |A|)$. Any hyperplane not passing through the center (a measure-zero event) places at most one member of each antipodal pair (and not the center) on its minority side, so pairing antipodal sites into Bell pairs (with a product state at the center if $k$ is odd) saturates $\min(|A|, k - |A|)$ simultaneously on almost every hyperplane cut. Integrating over all directions proves that $\max_T \Cent(T, X)/W(X)$ equals the antipodal Bell wire sum divided by $W(X)$: $3/2 = 1.500$ ($2\mathrm{D}\;5^2$), $16/7 \approx 2.286$ ($2\mathrm{D}\;8^2$), $64/15 \approx 4.267$ ($2\mathrm{D}\;16^2$), $1 + \sqrt{2} \approx 2.414$ ($3\mathrm{D}\;3^3$), and $(4\sqrt{2}+2\sqrt{10})/3 \approx 3.994$ ($3\mathrm{D}\;4^3$). In particular, on matched $16$-leg cross sections the kinematic ceiling is slightly lower in 3D ($3.994$) than in 2D ($4.267$), though kinematic ceilings bound state support rather than determining finite-temperature sample distributions.
    \item \textbf{Finite-slab crossover versus bulk phase boundaries:} Against the Hasenbusch \emph{et al.} 3D Nishimori multicritical point $(p_-^* = 0.23180(4), \beta_N^* = 0.59909(11))$~\cite{Hasenbusch2007Nishimori} and Janus bulk $p = 0.50$ transition $\beta_c^{\mathrm{SG}} \approx 0.9075$~\cite{BaityJesi2013Janus}, linear interpolation of the shared-seed $p = 0.50$ curves crosses $1.0$ at $\beta_\times = 0.723$ ($95\%$ fixed-grid bootstrap CI $[0.714, 0.732]$, excluding grid-discretization bias) on $3^3$ and $\beta_\times = 0.553$ ($[0.549, 0.557]$) on $4^3$---well inside the bulk paramagnetic regime (presumably reflecting finite-slab correlation lengths, an interpretation requiring independent correlation-length measurement). Along $\beta_N(p)$ [Fig.~\ref{fig:fig7}(d), independent per-$p$ batches], the crossing shifts from $p_\times \approx 0.189$ on $3^3$ [where $(0.2318, 0.5991)$ gives $0.898 \pm 0.005$, $M = 120$] to $p_\times \approx 0.255$ on $4^3$ [where $(0.2318, 0.5991)$ gives $1.102 \pm 0.007$, $M = 80$]. Thus $[\Cent]_J / W_{\mathrm{cut}} > 1$ is strictly a finite-slab multi-channel diagnostic rather than a bulk phase-boundary locator.
\end{enumerate}

\section{Discussion and Conclusion}
\label{sec:conclusion}

As a brief field-theoretic outlook, in zero external field and open (or topologically trivial) boundary conditions, Kramers--Wannier duality~\cite{KramersWannier1941, Wegner1971} maps the self-dual 2D ferromagnetic Ising model onto a dual 0-form spin model whose boundary insertions are linked by 1D disorder lines, whereas the 3D ferromagnetic Ising model maps onto Wegner's 3D $\mathbb{Z}_2$ lattice gauge theory~\cite{Wegner1971} (with local vertex star gauge transformations on dual links $e^*$, plaquette weights $\tilde{\beta}$ satisfying $\tanh\beta = e^{-2\tilde{\beta}}$, and an emergent global 1-form symmetry acting on closed Wilson loops~\cite{Gaiotto2015}; on periodic 3D tori, exact duality further sums over nontrivial $\mathbb{Z}_2$ cohomology sectors). While strong-coupling Wilson-loop expansions sum over admissible spanning surfaces (dominated by minimal area only in leading confining regimes, without an established equivalence to spatial cut entropy), this contrast between 1D defect lines and 2D gauge surfaces offers heuristic motivation for exploring higher-dimensional analogues of spatial tensor pricing.

In conclusion, we have studied the spatially projected base-polytope intrinsic volume $\Cent(T, X) = \frac{1}{2}V_1(X B(f_T))$ for geometry-weighted hyperplane cut entropies, established a seminorm cuboid height-crossing bound verified by deterministic $8!$-permutation base-polytope evaluation, compared multi-cut averaging against uniform and axial baselines across depth-controlled 2D and 3D $\pm J$ slabs, and calibrated 2D/3D HOTRG, Gilt filtering, and finite-size 2D ring central-charge recovery.

\section*{Acknowledgements}
We acknowledge the use of large language models (LLMs) for assistance in the development and review of the code, text editing, and language refinement.


\appendix

\section{Proofs of Base-Polytope, Coarea, and Polygon Theorems}
\label{app:proofs}

\subsection{Proof of Proposition~\ref{prop:base_polytope} and Corollary~\ref{cor:cuboid_crossing}}
\label{app:proof_prop1}

\begin{proof}
(1) Normalize $T$ to $\|T\| = 1$, defining pure state $\rho = |T\rangle\langle T|$. Strong Subadditivity gives $S_{\mathrm{vN}}(A) + S_{\mathrm{vN}}(B) \ge S_{\mathrm{vN}}(A \cup B) + S_{\mathrm{vN}}(A \cap B)$, and purity gives $f_T(A) = f_T(A^c)$ with $f_T(\emptyset) = f_T(J) = 0$. For $w \in \mathbb{R}^k$ sorted as $w_{\pi(1)} \le \cdots \le w_{\pi(k)}$, set $u = -w$ ($u_{\pi(1)} \ge \cdots \ge u_{\pi(k)}$). The inner sum in Eq.~\eqref{eq:C_ATG_def} equals the Lov\'asz extension $\hat{f}_T(u) = \sum_{m=1}^{k-1} (u_{\pi(m)} - u_{\pi(m+1)}) f_T(A_\pi(m))$~\cite{Bach2013Submodular}, which by Edmonds' greedy theorem equals $h_{B(f_T)}(u) = \max_{y \in B(f_T)} \langle u, y\rangle$. Complement symmetry $f_T(A) = f_T(A^c)$ implies $B(f_T) = -B(f_T)$, so $h_{B(f_T)}(-X^\top g) = h_{B(f_T)}(X^\top g) = h_{X B(f_T)}(g)$ with $X B(f_T) = -X B(f_T)$. Since $V_1(K) = \sqrt{2\pi}\,\mathbb{E}_g[h_K(g)] = 2\sqrt{\pi/2}\,\mathbb{E}_g[h_K(g)]$ for $K = -K$, $\Cent(T, X) = \frac{1}{2}V_1(X B(f_T))$.

(2) On $\langle r \rangle_X$, every nontrivial cut has $r$ equal singular values, giving $\mathcal{I}_{\mathrm{alg}} = \mathcal{I}_{\mathrm{ent}} = \log_2 r$ and telescoping Eq.~\eqref{eq:C_ATG_def} to $W(X)\log_2 r$. Under $T_1 \otimes T_2$ on disjoint leg sets $X_1 \sqcup X_2$, half-space matricizations factorize as Kronecker products, so exact rank multiplies and Schmidt spectra convolve; cut-entropy additivity $f_{T_1 \otimes T_2}(A_1 \sqcup A_2) = f_{T_1}(A_1) + f_{T_2}(A_2)$ implies support-function additivity $h_{X B(f_{T_1 \otimes T_2})}(g) = h_{X_1 B(f_{T_1})}(g) + h_{X_2 B(f_{T_2})}(g)$ and hence the Minkowski sum $X B(f_{T_1 \otimes T_2}) = X_1 B(f_{T_1}) + X_2 B(f_{T_2})$. The non-additivity example for $0 < \varepsilon < 1$ follows directly from $(1, t, \dots, t)^{\otimes 2}$ having entries $\{1$, $t$ ($2m$ times), $t^2$ ($m^2$ times)$\}$ with $t^2 < \varepsilon < t$.

(3) Cutting $G = (V_{\mathrm{int}} \sqcup J, E)$ across $V_{g,\tau} = \{v : \langle g, x_v\rangle \le \tau\}$ factors $M_{X \cap H_{g,\tau}^-}(T)$ through $\bigotimes_{e \in \delta(V_{g,\tau})} \mathbb{K}^{\chi_e}$. Defining $I_e(g,\tau) = 1$ if $\tau$ separates $\langle g, x_u\rangle$ and $\langle g, x_v\rangle$ (and $0$ otherwise),
\begin{equation}
    \mathcal{I}_{\mathrm{ent}}(T; X \cap H_{g,\tau}^-)
    \;\le\; \log_2 \rank M_{X \cap H_{g,\tau}^-}(T)
    \;\le\; \sum_{e=(u,v)\in E} (\log_2 \chi_e)\,I_e(g, \tau).
\end{equation}
Integrating over $\tau \in \mathbb{R}$ gives $\sum_{e=(u,v)} (\log_2\chi_e)\,|\langle g, x_u - x_v\rangle|$; taking $\sqrt{\pi/2}\,\mathbb{E}_g$ yields Eq.~\eqref{eq:network_wire_bound}.

For Corollary~\ref{cor:cuboid_crossing}, subadditivity and central symmetry of $u \mapsto h_{B(f_T)}(u)$ make $X \mapsto \sqrt{\pi/2}\,\mathbb{E}_g[h_{B(f_T)}(X^\top g)] = \Cent(T, X)$ a seminorm, giving $|\Cent(T, X) - \Cent(T, Y)| \le \Cent(T, X - Y)$. On the $1 \times 1 \times h$ cuboid $X(h)$, $X(h_2) - X(h_1)$ places the four bottom legs at $(0, 0, 0)$ and the four top legs at $(0, 0, h_2 - h_1)$, a two-point set of chord length $|h_2 - h_1|$ carrying cut entropy $S_z$, so $\Cent(T, X(h_2) - X(h_1)) = |h_2 - h_1|\,S_z$ and Eq.~\eqref{eq:cuboid_lipschitz} follows.
\end{proof}

\subsection{Proof of Theorem~\ref{thm:coarea_crossover} (Conditional Coarea Crossover)}
\label{app:proof_coarea}

\begin{proof}
Setting $g = r\hat{u}$ ($r = \|g\|_2$, $\hat{u} \sim \mathrm{Unif}(\mathbb{S}^2)$) and $\tau = r h$ with $\kappa_3 = 2$ gives
\begin{equation}
    \Cmode(T_L, X_L) \;=\; 2\;\mathbb{E}_{\hat{u} \sim \mathrm{Unif}(\mathbb{S}^2)}\!\left[
        \int_{-\infty}^{+\infty} \mathcal{I}_{\mathrm{mode}}\!\bigl(T_L;\; X_L \cap H_{\hat{u}, h}^-\bigr)\,dh
    \right].
\end{equation}
In Part~(1), up to zero-measure endpoints, $X_L \cap H_{\hat{u}, h}^-$ is nontrivial on $[\min_{x \in X_L}\langle \hat{u}, x\rangle,\allowbreak\; \max_{x \in X_L}\langle \hat{u}, x\rangle)$, yielding $m_0 V_1(\conv X_L) + o(L) = m_0 L V_1(K) + o(L)$. In Part~(2), applying Federer's coarea formula~\cite{Federer1959} to $f_{\hat{u}}(x) = \langle \hat{u}, x\rangle$ on $\Sigma_L = \partial K_L$ [outward normal $\hat{n}(x)$, tangential Jacobian $\sqrt{1 - \langle \hat{u}, \hat{n}(x)\rangle^2}$] gives
\begin{equation}
    \int_{-\infty}^{+\infty} \mathcal{H}^1\!\bigl(\Sigma_L \cap \Pi_{\hat{u}, h}\bigr)\,dh
    \;=\; \int_{\Sigma_L} \sqrt{1 - \langle \hat{u}, \hat{n}(x)\rangle^2}\;d\mathcal{H}^2(x).
\end{equation}
Taking $\mathbb{E}_{\hat{u}}$ via Fubini's theorem uses $\frac{1}{2}\int_{-1}^1 \sqrt{1 - t^2}\,dt = \pi/4$; multiplying by $2\sigma_{\mathrm{ent}}$ and bounding the remainder by $2\,\mathbb{E}_{\hat{u}}\int |r_L|\,dh = o(L^2)$ gives $\frac{\pi}{2}\sigma_{\mathrm{ent}}\Area_2(\Sigma_L) + o(L^2) = \pi\sigma_{\mathrm{ent}} L^2 V_2(K) + o(L^2)$.
\end{proof}

\subsection{Proof of Theorem~\ref{thm:clifford_torus} and Exact Cut Weights}
\label{app:proof_clifford}
\label{app:square_weights}

\begin{proof}[Proof of Theorem~\ref{thm:clifford_torus}]
Shifting $n_a \mapsto (n_a + 1) \bmod L_a$ rotates the $a$-th $\mathbb{R}^2$ factor by $2\pi/L_a$, giving nearest-neighbor chord length $2 R_a \sin(\pi/L_a) = 1$. Since $g = (g^{(1)}, \dots, g^{(d)}) \sim \mathcal{N}(0, I_{2d})$ splits across orthogonal $\mathbb{R}^2$ factors and $\mathrm{Im}\,\Phi = S_1 \times \cdots \times S_d$, $\max_{x \in \mathrm{Im}\,\Phi}\langle g, x\rangle = \sum_{a=1}^d \max_{y \in S_a}\langle g^{(a)}, y\rangle$, summing $W_{\mathrm{2D}}(S_a) = L_a/2$ over $a = 1, \dots, d$.
\end{proof}

\paragraph{Exact chamber weights for planar sets and 2D/3D HOTRG blocks.}
For coplanar $X \subset \mathbb{R}^2$, sorting pairwise perpendicular angles $\theta_{ij} = \operatorname{atan2}(-(x_j - x_i), y_j - y_i) \bmod \pi$ partitions $[0, \pi)$ into constant-order chambers $[\alpha_r, \alpha_{r+1}]$ with exact gap weights $\Delta w_{r,m} = \frac{1}{2}[\Delta x_m(\sin\alpha_{r+1} - \sin\alpha_r) +\allowbreak \Delta y_m(\cos\alpha_r - \cos\alpha_{r+1})]$. On the $D_4$-symmetric 2D diamond $\{(\pm a, 0), (0, \pm a)\}$ ($a = L_n/2, W = 2\sqrt{2}a$), this gives $\tilde{c}_n = (2 - \sqrt{2})S_{\mathrm{1\text{-}face}} + (\sqrt{2} - 1)S_{\mathrm{diag}}$.

On the 3D regular octahedron $\{\pm \frac{L}{2}e_1, \pm \frac{L}{2}e_2, \pm \frac{L}{2}e_3\}$, let $a_1 \ge a_2 \ge a_3 \ge 0$ be the sorted moduli $(|g_1|, |g_2|, |g_3|)$ of $g \sim \mathcal{N}(0, I_3)$. In each of the $48$ signed octant chambers, the sorted projections $\pm \frac{L}{2}a_j$ assign total weights $L(M_1 - M_2)$ across the $6$ single-face cuts, $L(M_2 - M_3)$ across the $12$ adjacent-pair cuts, and $L M_3$ across the $4$ canonical antipodal-octant triple cuts, where $M_j = \sqrt{\pi/2}\,\mathbb{E}[a_j]$. Recognizing $a_1$ and $a_1 + a_2$ as support functions of the unit octahedron ($12$ edges of length $\sqrt{2}$, normal angle $\arccos(1/3)$) and cuboctahedron ($24$ edges of length $\sqrt{2}$, normal angle $\arccos(1/\sqrt{3})$), Eq.~\eqref{eq:W_3d_steiner} gives $M_1 = \frac{3\sqrt{2}\arccos(1/3)}{\pi}$, $M_1 + M_2 = \frac{6\sqrt{2}\arccos(1/\sqrt{3})}{\pi}$, and $M_1 + M_2 + M_3 = 3$, yielding exact weights $w_{\mathrm{single}} = \frac{L}{6}(M_1 - M_2)$, $w_{\mathrm{pair}} = \frac{L}{12}(M_2 - M_3)$, and $w_{\mathrm{triple}} = \frac{L}{4}M_3$.

\subsection{Proof of Theorem~\ref{thm:cft_slope} (Polygon Weights and Asymptotics)}
\label{app:proof_cft}

\begin{proof}
For $g \in \mathbb{R}^2$ in general position, let $H_m(g)$ ($0 \le m \le L$, with $H_0 = H_L = 0$) denote the sum of the $m$ largest vertex projections $\langle g, x_j\rangle$ of the centered unit-side regular $L$-gon $S^1_L$ ($W(S^1_L) = L/2$). By convexity of $S^1_L$, the $m$ maximizing vertices form a contiguous arc of $m$ vertices, and the set of all $L$ contiguous $m$-vertex vector sums forms a rotated regular $L$-gon $q_m R_m \conv(S^1_L)$ ($R_m \in \mathrm{SO}(2)$) scaled by $q_m = \sin(\pi m / L) / \sin(\pi / L)$. Hence $H_m(g) = h_{q_m R_m \conv(S^1_L)}(g)$ pointwise, and rotational invariance of $g \sim \mathcal{N}(0, I_2)$ yields $\sqrt{2\pi}\,\mathbb{E}_g[H_m(g)] = q_m W(S^1_L)$. Because the $m$-th sorted gap ($1 \le m \le L - 1$, separating the $L - m$ smallest from the $m$ largest projections, both contiguous arcs of lengths $m$ and $L - m$) equals $[H_m(g) - H_{m-1}(g)] - [H_{m+1}(g) - H_m(g)] = 2 H_m(g) - H_{m-1}(g) - H_{m+1}(g)$ with $S_L(L - m) = S_L(m)$, taking $\sqrt{\pi/2}\,\mathbb{E}_g$ and dividing by $W(S^1_L)$ gives immediately
\begin{equation}
    w_{m,L} \;=\; \frac{2 q_m - q_{m-1} - q_{m+1}}{2}
    \;=\; \frac{1 - \cos(\pi/L)}{\sin(\pi/L)}\,\sin\!\left(\frac{\pi m}{L}\right)
    \;=\; \tan\!\left(\frac{\pi}{2L}\right)\sin\!\left(\frac{\pi m}{L}\right),
\end{equation}
proving Eq.~\eqref{eq:exact_polygon_sum}.

For the geometric chord sum
\begin{equation}
    D_L \;\equiv\; (\ln 2)\Phi_L - \bigl[\ln(L/\pi) + \ln 2 - 1\bigr]
    \;=\; \tan\!\left(\frac{\pi}{2L}\right)\sum_{m=1}^{L-1} \sin\!\left(\frac{\pi m}{L}\right)\ln\sin\!\left(\frac{\pi m}{L}\right) - (\ln 2 - 1),
\end{equation}
let $Q_L(f) \equiv \frac{1}{2L}[f(0) + f(1)] + \frac{1}{L}\sum_{m=1}^{L-1} f(m/L)$ denote the composite trapezoidal rule with half-weights at both endpoints, and define $\psi(x) = \frac{\pi}{2}\sin(\pi x)\ln\sin(\pi x)$ on $[0, 1]$ [with $\psi(0) = \psi(1) = 0$ and $\int_0^1 \psi(x)\,dx = \ln 2 - 1$]. Because $\psi(0) = \psi(1) = 0$, the interior sum $\frac{1}{L}\sum_{m=1}^{L-1}\psi(m/L)$ equals $Q_L(\psi)$. Subtracting the endpoint singularities $\psi_{\mathrm{sing}}(x) = \frac{\pi^2}{2}[x\ln(\pi x) + (1 - x)\ln(\pi(1 - x))]$ splits $Q_L(\psi) = Q_L(\psi_{\mathrm{reg}}) + Q_L(\psi_{\mathrm{sing}})$, where $\psi_{\mathrm{reg}} = \psi - \psi_{\mathrm{sing}}$ has integrable second derivative on $[0, 1]$, giving $Q_L(\psi_{\mathrm{reg}}) - \int_0^1 \psi_{\mathrm{reg}}(x)\,dx = \mathcal{O}(L^{-2})$ [equivalently, the bare interior sums of $\psi_{\mathrm{reg}}$ and $\psi_{\mathrm{sing}}$ carry opposite endpoint offsets $\pm \frac{\pi^2\ln\pi}{2L}$ from $\psi_{\mathrm{sing}}(0) = \psi_{\mathrm{sing}}(1) = \frac{\pi^2}{2}\ln\pi$ that cancel in their sum]. Combining the half-endpoint term $\frac{1}{2L}[\psi_{\mathrm{sing}}(0) + \psi_{\mathrm{sing}}(1)] = \frac{\pi^2\ln\pi}{2L}$ with the exact Euler--Maclaurin sum $\sum_{m=1}^{L-1} m\ln m = (\frac{L^2}{2} - \frac{L}{2} + \frac{1}{12})\ln L - \frac{L^2}{4} + \mathcal{O}(1)$ yields $Q_L(\psi_{\mathrm{sing}}) - \int_0^1 \psi_{\mathrm{sing}}(x)\,dx = +\frac{\pi^2}{12}\frac{\ln L}{L^2} + \mathcal{O}(L^{-2})$, while $\tan(\frac{\pi}{2L}) = \frac{\pi}{2L}[1 + \mathcal{O}(L^{-2})]$ contributes only $\mathcal{O}(L^{-2})$. Dividing by $\ln 2$ gives Eq.~\eqref{eq:cft_slope_theorem}.
\end{proof}

\section{Symmetric-Split 3D HOTRG and 2D Gilt Algorithms}
\label{app:algorithms}

\subsection{Memory-Efficient \texorpdfstring{$\mathcal{O}(D^8 + D^7\chi^4)$}{O(D8 + D7 chi4)} 3D HOTRG Contraction}
\label{app:hotrg_3d}

To merge two 6-leg 3D tensors $T_{x_1, m, y_1, y'_1, z_1, z'_1}$ and $T_{m, x_2, y_2, y'_2, z_2, z'_2}$ of bond dimension $D$ along the $x$-axis without materializing the $D^{10}$ unprojected tensor:
\begin{enumerate}
    \item \textbf{Exact $\mathcal{O}(D^8)$ HOSVD Gram construction:} Form partial Gram contractions $Q^{(L)}_{(m, y_1), (\tilde{m}, \tilde{y}_1)}$ and $Q^{(R)}_{(m, y_2), (\tilde{m}, \tilde{y}_2)}$ by summing over the remaining four indices via $(D^2 \times D^4)(D^4 \times D^2)$ matrix multiplications ($\mathcal{O}(D^8)$ FLOPs each), then contract $Q^{(L)}$ with $Q^{(R)}$ over $(m, \tilde{m})$ in $\mathcal{O}(D^6)$ FLOPs to form the $D^2 \times D^2$ HOSVD Gram matrix $G_y^{(+)}$, selecting isometric projectors $U_y$ of shape $(D, D, \chi_y)$ and $U_z$ of shape $(D, D, \chi_z)$~\cite{Xie2012HOTRG}.
    \item \textbf{Symmetric-split $\mathcal{O}(D^7\chi_y^2\chi_z^2)$ update:} Sequentially absorb $-y, -z$ projectors into the left tensor and $+y, +z$ projectors into the right tensor ($\mathcal{O}(D^7\chi + D^7\chi^2)$ dense FLOPs):
    \begin{align}
        A_{x_1 Y Z;\, m y_2 y'_1 z_2 z'_1} &\;=\; \sum_{y_1, z_1} T_{x_1 m y_1 y'_1 z_1 z'_1}\,(U_y)_{y_1 y_2 Y}\,(U_z)_{z_1 z_2 Z},\\
        B_{m y_2 y'_1 z_2 z'_1;\, x_2 Y' Z'} &\;=\; \sum_{y'_2, z'_2} T_{m x_2 y_2 y'_2 z_2 z'_2}\,(U_y)_{y'_1 y'_2 Y'}\,(U_z)_{z'_1 z'_2 Z'}.
    \end{align}
    Multiplying $T^{(\mathrm{new})} = A \cdot B$ as a $(D\chi_y\chi_z \times D^5) \times (D^5 \times D\chi_y\chi_z)$ matrix product costs $\mathcal{O}(D^7\chi_y^2\chi_z^2) = \mathcal{O}(D^7\chi^4)$ FLOPs ($\mathcal{O}(D^{11})$ when $\chi = D$) while storing $D^6\chi^2$ float64 entries per half-matrix ($13.4\,\mathrm{MB}$ / $12.8\,\mathrm{MiB}$ at $D = \chi = 6$); cyclic leg permutation repeats the step along $y$ and $z$.
\end{enumerate}

\subsection{2D Gilt Plaquette Loop Filter}
\label{app:gilt_2d}

Following Ref.~\cite{Hauru2018Gilt}, on a $2 \times 2$ plaquette of 4-leg tensors $T_{x^-, x^+, y^-, y^+}$ with horizontal dimension $D_h$ and vertical dimension $D_v$, tracing out exterior corner legs forms four corner matrices of alternating shapes $D_v^2 \times D_h^2$ ($E^{(\mathrm{TL})}, E^{(\mathrm{BR})}$) and $D_h^2 \times D_v^2$ ($E^{(\mathrm{BL})}, E^{(\mathrm{TR})}$). Their cyclic product defines the $D_h^2 \times D_h^2$ bond environment
\begin{equation}
    \Upsilon_{(a_1, a_2), (\tilde{a}_1, \tilde{a}_2)} \;=\; \bigl[E^{(\mathrm{TR})} E^{(\mathrm{BR})} E^{(\mathrm{BL})} E^{(\mathrm{TL})}\bigr]_{(a_2,\tilde{a}_2), (a_1,\tilde{a}_1)}.
\end{equation} Eigendecomposing $\Upsilon = \sum_i \lambda_i U_i \otimes U_i$ ($s_i^2 = \lambda_i / \lambda_{\max}$) and soft-filtering loop traces $t_i = \mathrm{Tr}(U_i)$ via $R = \sum_i t_i [s_i^2 / (s_i^2 + \epsilon_{\mathrm{gilt}}^2)] U_i$ ($6$ passes per orientation, singular-value cutoff $10^{-3}$) yields low-rank factors $R \approx Q_L Q_R^\top$ applied sequentially to horizontal and vertical bonds at the end of each isotropic RG step.

\end{document}